\documentclass[11pt,a4paper]{article}
\usepackage[margin=22mm,top=21mm,bottom=24mm]{geometry}
\usepackage{placeins}
\usepackage{cite}
\usepackage{caption}
\usepackage{graphicx,amsmath,amssymb,amsthm,booktabs}
\usepackage[T1]{fontenc}
\usepackage{microtype}
\usepackage[hidelinks]{hyperref}
\newtheorem{proposition}{Proposition}
\newcommand{\dd}{\mathrm{d}}
\newcommand{\Msun}{M_\odot}
\newcommand{\rhos}{\rho_{\mathrm{s}}}
\newcommand{\sslope}{s_{\mathrm{s}}}
\newcommand{\diag}{\mathrm{diag}}
\hypersetup{pdftitle={Stress transport and radial stability bounds for anisotropic relativistic stars},pdfauthor={Nihar Deshpande and D. M. Pandya}}
\begin{document}
\title{Stress transport and radial stability bounds for anisotropic relativistic stars}
\author{Nihar Deshpande$^{1}$ and D. M. Pandya$^{2}$\\[6pt]
\small $^{1}$Department of Physics, Birla Institute of Technology and Science, Pilani,\\
\small Hyderabad Campus, Hyderabad 500078, Telangana, India\\
\small $^{2}$Department of Mathematics, School of Technology, Pandit Deendayal Energy University,\\
\small Raisan, Gandhinagar 382426, Gujarat, India\\[3pt]
\small Correspondence: \href{mailto:dishantpandya777@gmail.com}{dishantpandya777@gmail.com}}
\date{}
\maketitle
\begin{abstract}
On a fixed anisotropic stellar equilibrium, a smooth change in how the stress difference is carried between layers can reverse radial stability. We examine responses interpolating between anisotropy held fixed at each areal radius and anisotropy carried with each moving shell. The minimum fundamental eigenvalue over all spatially constant interpolations equals the smaller endpoint value. When the fraction varies with radius, the sign of the equilibrium anisotropy gradient selects the minimizing response in this class. In a Krori--Barua star the endpoint values are $\omega_0^2R^2=+0.05421$ and $+0.01182$, yet a smooth radial fraction gives $-0.00804$. We also ask whether the central timing masses of pulsars J0740+6620 and J0437$-$4715 fit one static sequence at a common surface density. We require nonnegative tangential surface pressure and radial stability throughout the chosen response class on the branch connected to the weak-field limit. At a surface pressure--density slope $(\mathrm{d}p_r/\mathrm{d}\rho)_R=1/2$, none of three Krori--Barua sequences spans the mass ratio of 1.467, even for the uniform class. At a slope of 0.45 two sequences span it even for all radial fractions. At that slope the maximum static radii at the central masses are 8.97 km for J0437$-$4715 ($1.418\,\Msun$) and 9.81 km for J0740+6620 ($2.080\,\Msun$). Both lie below the marginal 16th-percentile equatorial radii in the selected pulse-profile analyses.
\end{abstract}

\section{Introduction}\label{sec:intro}
\begin{figure}[!tbp]
\centering\includegraphics[width=.95\linewidth]{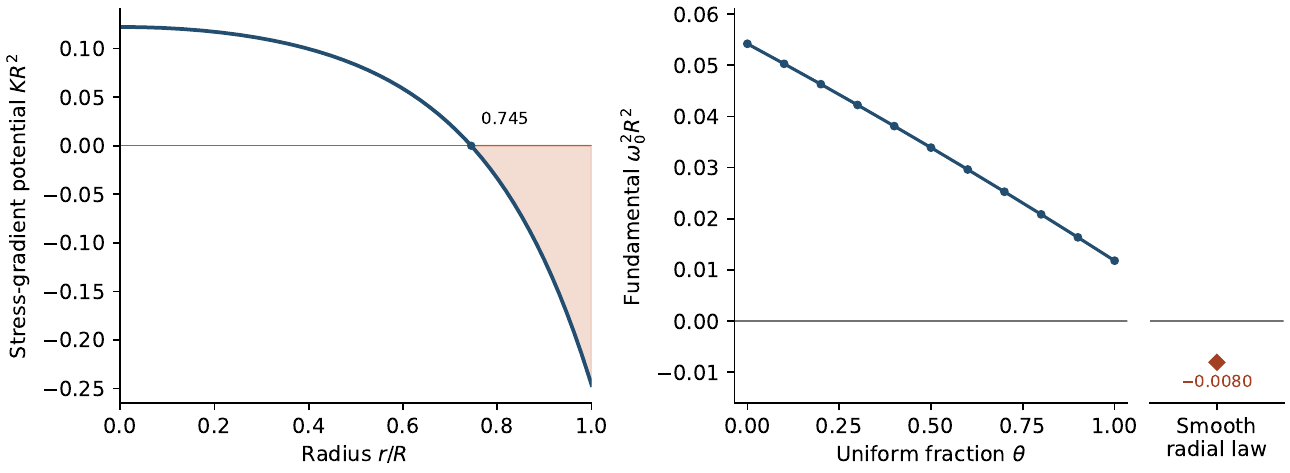}
\caption{Stability of one Krori--Barua star under uniform and radially varying stress transport. Left, the potential $K$ has the sign of the anisotropy gradient and is negative in the shaded outer layers. The least stable response transports the equilibrium anisotropy with the material there and holds it fixed at each radius elsewhere. Right, the fundamental squared frequency is positive for all spatially constant fractions $\theta$. The diamond gives the negative value for a single smooth, radially varying fraction. The calculation uses the modified-Chaplygin pressure law, $\eta=0.89$, $\sslope=1/2$ and $\epsilon R^2=0.01$ (Section~\ref{sec:variable}).}\label{fig:variable}
\end{figure}

The radial restoring force on a displaced fluid shell depends on how its radial and tangential stresses change. In a static spherical star, the equilibrium determines the stress difference $\sigma=p_t-p_r$. Its response to displacement requires a prescription for the perturbed material. For a shell displaced by $\xi$, we take the Eulerian change to be $\delta\sigma=-\theta(r)\xi\sigma'$, where $0\leq\theta(r)\leq1$. Can the fundamental squared frequency change sign on a fixed equilibrium if different layers transport different fractions of the stress difference? Figure~\ref{fig:variable} exhibits such a change on a single Krori--Barua background.

Delgaty and Lake~\cite{delgaty1998} compared equilibrium acceptability tests for isotropic fluids. For anisotropic matter, a radial pressure law and a stress prescription together determine stellar structure~\cite{bowers1974anisotropic,dev2003,herrera1997}. More generally, neutron-star masses and radii constrain the dense-matter equation of state~\cite{lattimer2001neutron,lattimer2016equation,ozel,raai}. One may instead prescribe the radial metric potential, derive the density from the field equations, and reconstruct the tangential stress from radial force balance. Ivanov~\cite{ivanov2017} studied equilibrium acceptability in this construction. Here we ask which of its equilibria also admit stable radial motion.

Generating theorems supply families of anisotropic equilibria~\cite{luz2026}. We use the spatial potentials of Korkina--Orlyanskii (KO), Finch--Skea (FS) and Krori--Barua (KB)~\cite{koorig,maurya2018role,finch1989realistic,krori1975singularity}. In each case the radial pressure law determines the temporal potential through the field equations. Imposing a common surface density and comparing stars of equal mass isolates the effect of the chosen spatial geometry.

Denote the gravitational mass by $M$, the circumferential radius by $R$ and the compactness by $u=GM/(Rc^2)$. Within each family let $\eta=aR^2$, where $a$ sets the radial length scale. The KO potential, for example, fixes $u=\eta/[2(1+2\eta)]<1/4$. The value $1/4$ is approached at divergent central density. Buchdahl's bound and its anisotropic extensions instead require assumptions on the stress and density~\cite{buchdahl1959general,andreasson2008}.

For a finite-density surface with vanishing radial pressure, the tangential pressure depends on the density gradient and the radial pressure derivative there. For KO we find $p_t(R)<0$ for every finite $\eta>0$ whenever $(\mathrm{d}p_r/\mathrm{d}\rho)_R\geq1/4$. This excludes a positive-pressure fluid interpretation even if the dominant energy condition holds.

Anisotropic radial pulsations require a perturbative stress law~\cite{dev2003,pretel2023radial}. In some anisotropic sequences a mass maximum and the first radial instability occur at different equilibria~\cite{becerra2026}. We locate the latter from the zero frequency of the nodeless radial displacement. Nonradial modes pose a separate stability question~\cite{doneva2012,lau2024}.

Prasad et al.~\cite{prasad2021behavior} investigated Chaplygin matter in a Buchdahl geometry. Singh et al.~\cite{singh2020anisotropic} used a shifted polytrope in KO geometry. Horvat, Iliji\'c and Marunovi\'c~\cite{horvat2011} perturbed a specified quasi-local stress law, and Pretel~\cite{pretel2020,pretel2023radial} studied stability under several prescriptions. Santana et al.~\cite{santana2026} imposed two material responses on identical self-bound equilibria. They obtained frequency shifts of either sign, with a positive fundamental mode in all their examples. Here the gradient of the equilibrium stress difference enters the radial operator as an additive potential. The radial weight and boundary conditions are common to all transport fractions. The variational principle~\cite{reedsimon} then gives the exact minimum over this class. We also test whether two pulsars can share a density scale on a sequence passing the surface-pressure and class-wide radial-stability tests.

Sections~\ref{sec:construction}--\ref{sec:radial} develop the surface and pulsation criteria. Sections~\ref{sec:eoscomparison} and~\ref{sec:interpretation} apply them to three radial equations of state and two timed pulsars. Numerical checks are in Section~\ref{sec:numerics}. The appendices give the derivations, the anisotropic slow-rotation calculation and a tidal diagnostic whose value depends on surface matching.

\section{Equilibrium construction and radial closures}\label{sec:construction}
\subsection{Field equations and exterior matching}
We use geometrized units $G=c=1$ except when reporting physical units. The metric is
\begin{equation}
 \dd s^2=e^{2\psi(r)}\dd t^2-Z(r)^{-1}\dd r^2-r^2\bigl(\dd\theta^2+\sin^2\theta\,\dd\phi^2\bigr),\label{eq:metric}
\end{equation}
with $Z>0$ in the interior. The stress tensor in the comoving frame has principal components $(\rho,p_r,p_t,p_t)$, or $T^a{}_b=\diag(\rho,-p_r,-p_t,-p_t)$. A prime denotes a radial derivative unless another independent variable is specified. The density and Misner--Sharp mass obey
\begin{align}
 8\pi\rho&=\frac{1-Z}{r^2}-\frac{Z'}{r}, &
 m&=\frac{r}{2}(1-Z), & m'&=4\pi r^2\rho.\label{eq:massdensity}
\end{align}
The temporal potential follows from
\begin{equation}
 \psi'=\frac{m+4\pi r^3p_r}{r^2Z}.\label{eq:psiprime}
\end{equation}
Writing $\sigma=p_t-p_r$, stress conservation gives
\begin{equation}
 p_r'=-(\rho+p_r)\psi'+\frac{2\sigma}{r}.\label{eq:tov}
\end{equation}
Consequently, the tangential stress reconstructed from the radial closure is
\begin{equation}
 p_t=p_r+\frac{r}{2}\left[p_r'+(\rho+p_r)\psi'\right].\label{eq:ptreconstruct}
\end{equation}
The angular Einstein equation is then consistent with Eqs.~\eqref{eq:massdensity}--\eqref{eq:tov}; it is not an independent choice of material law.

The surface is the first zero of $p_r$, with $\rho(R)=\rhos>0$. We impose
\begin{equation}
 m(R)=M,\qquad Z(R)=1-2u,\qquad
 \psi(R)=\tfrac12\log(1-2u),\qquad p_r(R)=0.\label{eq:matching}
\end{equation}
Thus
\begin{equation}
 \psi(r)=\tfrac12\log(1-2u)-\int_r^R
 \frac{m(s)+4\pi s^3p_r(s)}{s^2Z(s)}\,\dd s.\label{eq:psiint}
\end{equation}
These are the usual spherical vacuum matching conditions without a singular surface layer. They require vanishing radial traction, not $p_t(R)=0$. A finite jump in the bulk tangential stress at the surface must not be confused with a delta-function surface stress tensor. The nonzero surface density likewise describes a self-bound boundary rather than an ordinary zero-density-surface fluid model. No crust or microscopic surface material is specified here.

\subsection{A common surface density and pressure--density slope}
Let
\begin{equation}
 q=\frac{\rho}{\rhos},\qquad
 \sslope=\left.\frac{\dd p_r}{\dd\rho}\right|_{\rho=\rhos}>0.\label{eq:surfaceslope}
\end{equation}
We compare three radial closures on $q\geq1$:
\begin{equation}
 \begin{aligned}
 p_r^{\mathrm{MCG}}&=\frac{\sslope\rhos}{2}(q-q^{-1}),
 & c_{r,\mathrm{MCG}}^2&=\frac{\sslope}{2}(1+q^{-2}),\\
 p_r^{\mathrm{lin}}&=\sslope\rhos(q-1),
 & c_{r,\mathrm{lin}}^2&=\sslope,\\
 p_r^{\mathrm{poly}}&=\frac{\sslope\rhos}{\gamma}(q^\gamma-1),
 & c_{r,\mathrm{poly}}^2&=\sslope q^{\gamma-1}.
 \end{aligned}\label{eq:eos}
\end{equation}
Here $c_r^2=\dd p_r/\dd\rho$ is the assumed radial adiabatic derivative, MCG denotes modified Chaplygin, and the last line is a \emph{shifted} polytrope. The fiducial values are
\begin{equation}
 \rhos\simeq1.156895\times10^{-4}\ \mathrm{km}^{-2}
       \simeq87.39\ \mathrm{MeV\,fm}^{-3},\quad
 \sslope=\frac12,\quad \gamma=\frac65.\label{eq:parameters}
\end{equation}
For the modified-Chaplygin form $p_r=\alpha\rho-\beta/\rho$, this means $\alpha=1/4$ and $\beta=\alpha\rhos^2\simeq3.346013\times10^{-9}\ \mathrm{km}^{-4}$. We choose the same fiducial scale for all three geometries to compare radii at the same mass. Appendix~\ref{app:repro} gives the numerical input at full precision. The mass-ratio test eliminates this scale, and Table~\ref{tab:slopes} varies the surface derivative separately.

At finite $\rhos$, an unshifted polytrope has $p_r(R)=K\rhos^\gamma>0$. Subtracting $K\rhos^\gamma$ in Eq.~\eqref{eq:eos} gives a free surface while allowing the exponent to vary at fixed surface derivative.

The derivative $c_r^2$ lies between $\sslope/2$ and $\sslope$ for the modified-Chaplygin closure, and equals $\sslope$ for the linear closure. For the shifted polytrope, causality of this radial derivative must be checked over the selected density range. With the values in Eq.~\eqref{eq:parameters}, $c_r^2\leq1$ requires $q\leq32$. The largest matched central ratio used here is $25.595522$, for which the shifted-polytropic derivative is $0.956319$. The same polytrope is not assumed causal at arbitrary central density. Nor is the background ratio $p_t'/\rho'$ identified with a physical transverse sound speed: that interpretation would require an independently specified material response.

\subsection{What is fixed in the comparison}
For each radial potential, the density profile determines $\rho(R)$ and hence the relation between $a$ and $\eta$. We solve the geometrical mass map for the target masses
\begin{equation}
 M/\Msun\in\{1.400,\ 1.806,\ 2.000,\ 2.080\}.\label{eq:targetmass}
\end{equation}
These four benchmark masses specify the grid for comparing interior profiles across changes of radial pressure law. They carry no observational weights. If the target mass occurs twice, we use the first crossing as $\eta$ increases. The mass range in Eq.~\eqref{eq:targetmass} lies on that connected branch for all three potentials.

The comparison fixes $p_r(\rho)$, $\rhos$, $\sslope$ and $M$. Each radial geometry gives its own scale $a$ and its own reconstructed $p_t$. Radial perturbations require a further prescription for $\delta\sigma$.

\section{Geometrical restrictions and the surface stress}\label{sec:geometry}
\subsection{The three mass--radius maps}
On a single equilibrium $a$ and $R$ are fixed. With $x=r/R$ and $\eta=aR^2$, the interior coordinate is $\chi=ar^2=\eta x^2$. It runs from zero at the centre to $\eta$ at the surface. Along a sequence, $\eta$ labels different equilibria. Define the dimensionless density shape $f_g(\chi)=8\pi\rho/a$, with $g\in\{\mathrm{KO},\mathrm{FS},\mathrm{KB}\}$. The potentials and density shapes are collected in Table~\ref{tab:geometry}. For all three, $f_g(0)=3$, $Z(0)=1$ and the leading central density variation is quadratic in $r$. The common surface-density condition gives
\begin{equation}
 a_g=\frac{8\pi\rhos}{f_g(\eta)},\qquad
 R_g^2=\frac{\eta f_g(\eta)}{8\pi\rhos},\qquad
 M_g=u_gR_g,\qquad \frac{\rho_c}{\rhos}=\frac{3}{f_g(\eta)}.\label{eq:geometrymaps}
\end{equation}
These identities do not contain a pressure parameter other than the chosen surface density. Changing the radial pressure law at fixed $\rhos$ and $\eta$ leaves $M$, $R$, $u$ and $\rho_c$ exactly unchanged; it changes $\psi$, $p_r$, $p_t$ and the response equations. This is an algebraic feature of the inverse construction, not evidence that physical stellar radii are insensitive to the equation of state.

\begin{table}[!htbp]
\caption{Prescribed radial geometries, density shapes and compactness maps. Here $\chi=ar^2$ and $\eta=aR^2$. Only the radial metric potential is prescribed; the temporal potential is obtained from Eq.~\eqref{eq:psiint}. The values in the last column are formal infinite-$\eta$ asymptotes, not stability or acceptability limits.}\label{tab:geometry}
\centering
\begin{tabular*}{\textwidth}{@{\extracolsep{\fill}}l c c c c}
\toprule
Family & $Z(\chi)$ & $f_g(\chi)$ & $u_g(\eta)$ & $u_g(\infty)$\\
\midrule
KO & $\dfrac{1+\chi}{1+2\chi}$ & $\dfrac{3+2\chi}{(1+2\chi)^2}$ & $\dfrac{\eta}{2(1+2\eta)}$ & $1/4$\\[7pt]
FS & $\dfrac{1}{1+\chi}$ & $\dfrac{3+\chi}{(1+\chi)^2}$ & $\dfrac{\eta}{2(1+\eta)}$ & $1/2$\\[7pt]
KB & $e^{-\chi}$ & $\dfrac{1-e^{-\chi}}{\chi}+2e^{-\chi}$ & $\dfrac{1-e^{-\eta}}{2}$ & $1/2$\\
\bottomrule
\end{tabular*}
\end{table}

\begin{figure}[!htbp]
\centering\includegraphics[width=119mm]{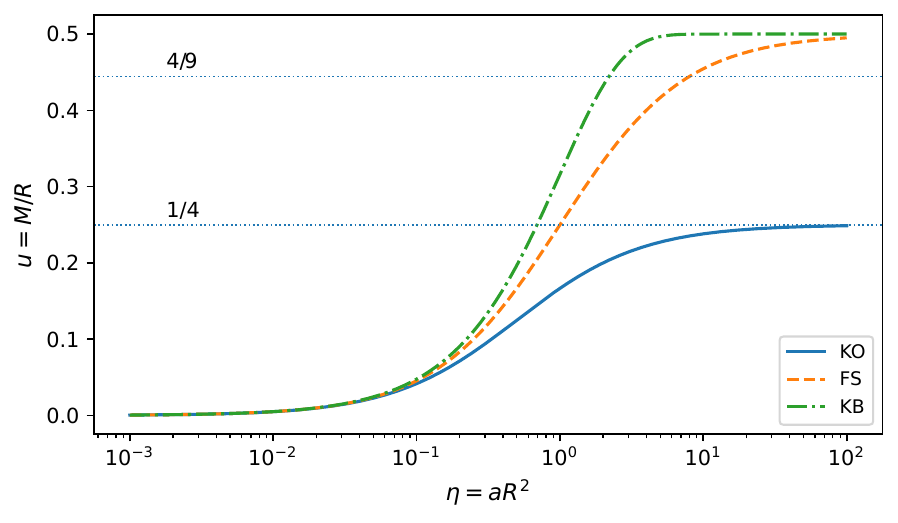}
\caption{Compactness maps of the prescribed radial potentials. The horizontal guides mark $u=1/4$ and the Buchdahl reference value $u=4/9$. No physical admissibility or radial-stability restriction is imposed in this formal plot.}\label{fig:compactness}
\end{figure}

For KO,
\begin{equation}
 \frac14-u_{\mathrm{KO}}=\frac{1}{4(1+2\eta)}>0.\label{eq:KOgap}
\end{equation}
At fixed $\rhos$, $a_{\mathrm{KO}}\sim16\pi\rhos\eta$ as $\eta\to\infty$ and $\rho_c=3a/(8\pi)$ diverges. The limit is therefore not attained by a regular finite-central-density member. The FS and KB asymptotes also occur with divergent central density. Figure~\ref{fig:compactness} separates these formal maps from the Buchdahl reference value $4/9$. Because the configurations are anisotropic, crossing that reference would not in itself violate Buchdahl's isotropic theorem. Conversely, an asymptote above $4/9$ does not show that an acceptable or stable configuration reaches it.

Table~\ref{tab:matched} lists the matched geometrical configurations. KO has the smallest radius and the largest central density at each selected mass. In the high-mass part of its branch, a substantial increase in central density produces only a small increase in mass. This concentration is not a central cusp: the density remains analytic at $r=0$. Its dynamical consequences are determined by the radial spectrum, not by the central density alone.

\begin{table}[!htbp]
\caption{Matched equilibria for the modified-Chaplygin closure with $\sslope{}=1/2$. The density scale is $\rhos{}=87.39\,\mathrm{MeV\,fm^{-3}}$. The last column gives the tangential pressure evaluated at the surface. The mass, radius, central density and surface-stress columns are unchanged for the other two radial closures in Eq.~\eqref{eq:eos}, because their surface densities and surface slopes are identical.}\label{tab:matched}
\centering
\begin{tabular*}{\textwidth}{@{\extracolsep{\fill}}l l r r r r r}
\toprule
$M/\Msun{}$ & Family & $\eta$ & $R\,[\mathrm{km}]$ & $u$ & $\rho_c\,[\mathrm{MeV\,fm^{-3}}]$ & $p_t(R)/\rhos{}$ \\
\midrule
1.400 & KO & 0.768445 & 13.650 & 0.151454 & 371.9 & $-0.327807$ \\
1.400 & FS & 0.374673 & 15.170 & 0.136277 & 146.8 & $-0.123373$ \\
1.400 & KB & 0.306168 & 15.677 & 0.131868 & 112.3 & $-0.033842$ \\
\midrule
1.806 & KO & 1.647085 & 13.905 & 0.191782 & 768.1 & $-0.349885$ \\
1.806 & FS & 0.488089 & 16.261 & 0.163999 & 166.4 & $-0.136010$ \\
1.806 & KB & 0.378387 & 16.930 & 0.157517 & 119.0 & $-0.036203$ \\
\midrule
2.000 & KO & 3.028722 & 13.763 & 0.214576 & 1441.7 & $-0.335970$ \\
2.000 & FS & 0.547241 & 16.700 & 0.176844 & 176.9 & $-0.139742$ \\
2.000 & KB & 0.413255 & 17.449 & 0.169253 & 122.4 & $-0.036475$ \\
\midrule
2.080 & KO & 4.602041 & 13.620 & 0.225500 & 2236.8 & $-0.319536$ \\
2.080 & FS & 0.572751 & 16.868 & 0.182086 & 181.5 & $-0.140828$ \\
2.080 & KB & 0.427755 & 17.650 & 0.174014 & 123.8 & $-0.036416$ \\
\bottomrule
\end{tabular*}
\end{table}

\begin{figure}[!htbp]
\centering\includegraphics[width=119mm]{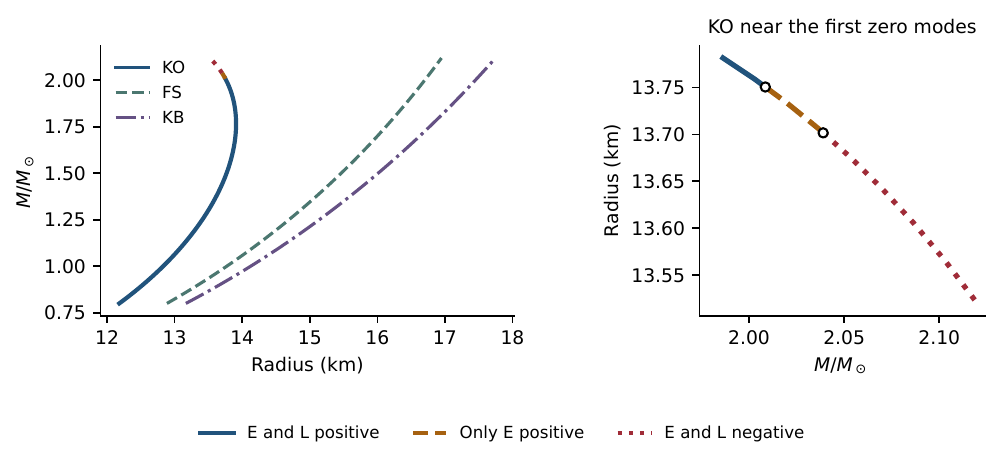}
\caption{Geometrical mass--radius sequences at a common surface density. On the modified-Chaplygin KO curve the solid, dashed and dotted segments respectively denote two positive fundamental eigenvalues, a positive E eigenvalue alone and two negative eigenvalues. The enlarged KO panel uses mass as its horizontal coordinate. Open circles mark the first L and E zero modes.}\label{fig:massradius}
\end{figure}

Figure~\ref{fig:massradius} shows the same mass--radius maps over a continuous mass interval. Since the pressure law does not enter Eq.~\eqref{eq:geometrymaps}, the curves are identical for the three closures in Eq.~\eqref{eq:eos}. A plot of these curves alone would conceal substantial changes in their radial stability. In particular, no turning-point argument is used to assign stability to their high-density portions.

\subsection{A boundary identity and a necessary non-tension condition}
Define the positive logarithmic density gradient at the surface by
\begin{equation}
 h_g(\eta)=-\frac{R\rho'(R)}{\rhos}
          =-\frac{2\eta f_g'(\eta)}{f_g(\eta)},\label{eq:hgradient}
\end{equation}
where the prime on $f_g$ denotes differentiation with respect to its argument. At a zero-radial-pressure surface, Eqs.~\eqref{eq:psiprime} and \eqref{eq:ptreconstruct} imply
\begin{equation}
 \boxed{\frac{p_t(R)}{\rhos}
 =\frac{u_g}{2(1-2u_g)}-\frac{\sslope h_g}{2}.}\label{eq:surfaceidentity}
\end{equation}
The first term comes from the gravitational potential gradient and the second from the radial pressure gradient. Pandya et al.~\cite{pandya2026boundary} obtained the same conservation-law relation for the effective stresses at a smoothly matched surface in linear $f(R,T)$ gravity. Here the stresses are those of matter in general relativity. Specifying the radial density gradient and pressure derivative turns the relation into an explicit sign test for each geometry.

A necessary condition for a nonnegative tangential surface pressure is therefore
\begin{equation}
 \sslope\leq s_{\max,g}(\eta)
 :=\frac{u_g}{(1-2u_g)h_g}.\label{eq:nonnegativecondition}
\end{equation}
At the surface this inequality links the prescribed density gradient to the slope of the radial equation of state. The sign of $p_t$ in the interior and the causal response of the material require separate tests. Keeping $\rhos$ and $\sslope$ fixed while changing the EOS functional form leaves Eq.~\eqref{eq:surfaceidentity} unchanged.

\begin{proposition}\label{prop:KO}
For the KO radial potential in Table~\ref{tab:geometry}, any differentiable radial closure with $p_r(\rhos)=0$ and $\sslope\geq1/4$ produces $p_t(R)<0$ for every finite $\eta>0$.
\end{proposition}
\begin{proof}
Substitution into Eq.~\eqref{eq:nonnegativecondition} gives
\begin{equation}
 s_{\max,\mathrm{KO}}(\eta)
 =\frac{(1+2\eta)(3+2\eta)}{8(1+\eta)(5+2\eta)}.\label{eq:KOslopelimit}
\end{equation}
For finite positive $\eta$,
\begin{equation}
 \frac14-s_{\max,\mathrm{KO}}
 =\frac{6\eta+7}{8(1+\eta)(2\eta+5)}>0.\label{eq:KOslopestrict}
\end{equation}
Since $h_{\mathrm{KO}}>0$, Eq.~\eqref{eq:surfaceidentity} is strictly negative when $\sslope\geq1/4$.
\end{proof}

Local boundary diagnostics have also been formulated in terms of curvature invariants, including for anisotropic interiors~\cite{gregoris2026}. Equation~\eqref{eq:surfaceidentity} addresses a different question: the zero-radial-pressure boundary has already been located, and the identity tests whether its prescribed density gradient is compatible with the sign of its tangential stress. The restriction is not an artifact of relabeling the radial coordinate. The coordinate $r$ is fixed by the area $4\pi r^2$, and the surface stress, compactness and logarithmic derivative with respect to areal radius are geometric or material quantities at that surface.

The obstruction applies to all three closures in Eq.~\eqref{eq:eos} at the chosen $\sslope=1/2$. More generally, it applies to the modified-Chaplygin family whenever $\alpha\geq1/8$, because $\sslope=2\alpha$. For $\sslope<1/4$, Eq.~\eqref{eq:KOslopelimit} remains the relevant necessary condition; the proposition does not exclude all such softer-surface choices. Differentiation gives
\begin{equation}
 \frac{\mathrm d s_{\max,\mathrm{KO}}}{\mathrm d\eta}
 =\frac{12\eta^2+28\eta+19}{8(1+\eta)^2(2\eta+5)^2}>0.
\end{equation}
Its limits at $\eta=0$ and $\eta\to\infty$ are $3/40$ and $1/4$. For $0<\sslope{}\leq3/40$ every finite positive $\eta$ gives a nonnegative surface stress. For $3/40<\sslope{}<1/4$ there is a unique threshold $s_{\max,\mathrm{KO}}(\eta_*)=\sslope{}$. The surface has tension below $\eta_*$, zero tangential stress at $\eta_*$ and positive tangential stress above it. For $\sslope{}\geq1/4$, Proposition~\ref{prop:KO} excludes the entire finite family. This classification concerns the surface alone.

\begin{figure}[!htbp]
\centering\includegraphics[width=119mm]{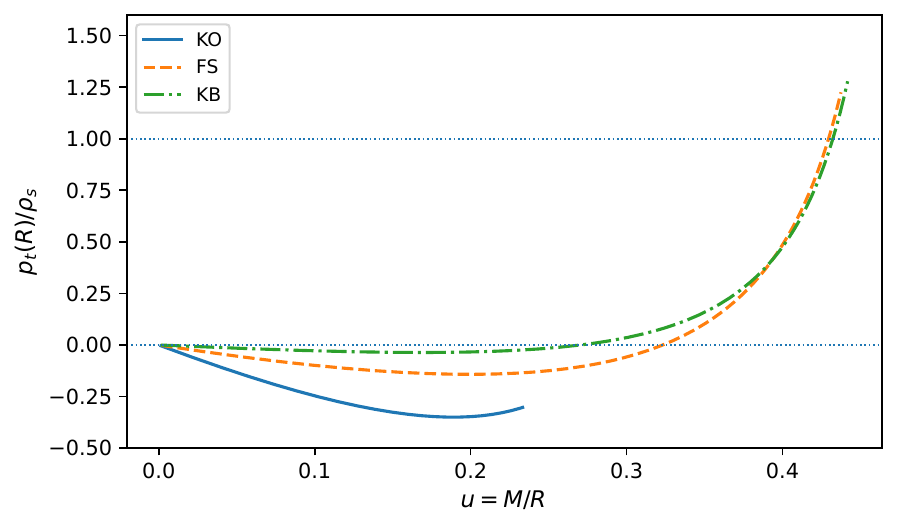}
\caption{Tangential surface stress for $\sslope{}=1/2$. Negative values denote tangential tension. The horizontal guides are $p_t(R)=0$ and $p_t(R)=\rhos{}$; the latter is the positive-pressure surface limit imposed by the dominant energy condition. The curves depend on the common surface derivative but not on the EOS functional form away from the surface.}\label{fig:surfacestress}
\end{figure}

For the fiducial surface derivative, the KO and FS boundary stresses simplify to
\begin{align}
 \frac{p_{t,\mathrm{KO}}(R)}{\rhos}
 &=-\frac{\eta(4\eta^2+20\eta+17)}{4(1+\eta)(1+2\eta)(3+2\eta)},\label{eq:KOstress}\\
 \frac{p_{t,\mathrm{FS}}(R)}{\rhos}
 &=\frac{\eta(\eta^2+2\eta-7)}{4(1+\eta)(3+\eta)}.\label{eq:FSstress}
\end{align}
The FS surface becomes non-tensile only for $\eta\geq\sqrt8-1$, or $u\geq0.323223$. For KB, the corresponding root of Eq.~\eqref{eq:surfaceidentity} is $\eta=0.778949$, or $u=0.270556$. Figure~\ref{fig:surfacestress} shows these differences. They are not encoded in a comparison of the formal compactness asymptotes alone.

The KB threshold is unique at $\sslope{}=1/2$. Multiplication of $4p_t(R)/\rhos{}$ by $e^\eta+2\eta-1>0$ gives
\begin{equation}
 N(\eta)=e^{2\eta}+(2\eta-4)e^\eta+3-4\eta^2 .
\end{equation}
Here $N(0)=N'(0)=0$, $N''(0)=-4$, and $N^{(3)}(\eta)=8e^{2\eta}+(2+2\eta)e^\eta>0$. Thus $N''$, then $N'$, and finally $N$ each cross zero once on the positive half-line. The finite-positive-$\eta$ sequence has negative tangential pressure below that crossing and nonnegative tangential pressure above it. For general $\sslope{}$ the corresponding numerator is $N_s=(e^\eta-1-4\sslope{})(e^\eta+2\eta-1)+4\sslope{}\eta(3-2\eta)$. It has $N_s(0)=N_s'(0)=0$, $N_s''(0)=6-20\sslope{}$ and $N_s'''=8e^{2\eta}+(2\eta+4-4\sslope{})e^\eta$. For $3/10<\sslope{}\leq1$ the same argument gives one positive threshold. For $0<\sslope{}\leq3/10$ all positive $\eta$ have $N_s>0$. In the latter case the stable weak-field branch extends to arbitrarily small mass at fixed surface density, by Eq.~\eqref{eq:acousticlimit} and $F(0)=0$. These two tests alone then give no finite mass-ratio ceiling.

\subsection{Energy conditions and their limitations}
The local screening conditions used here are
\begin{align}
 &\rho\geq0,\qquad \rho+p_r\geq0,\qquad \rho+p_t\geq0,\label{eq:NEC}\\
 &\rho\geq|p_r|,\qquad \rho\geq|p_t|,\qquad
 \rho+p_r+2p_t\geq0.\label{eq:DECSEC}
\end{align}
The first line includes the null-energy inequalities, while the second contains the dominant-energy inequalities and the additional strong-energy combination. These conditions permit tangential tension. Thus an energy-condition test cannot replace a separately stated requirement of positive principal pressures.

\begin{figure}[!htbp]
\centering\includegraphics[width=119mm]{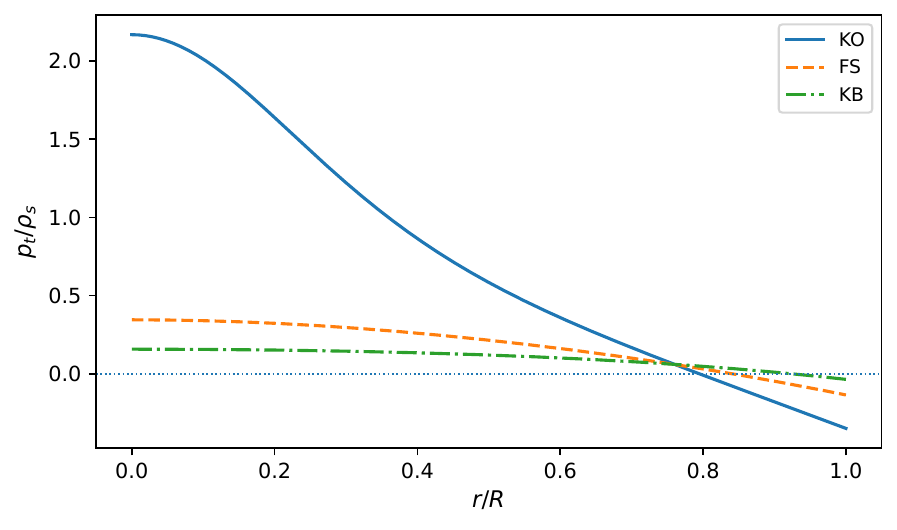}
\caption{Tangential pressure profiles at $M=1.806\,\Msun{}$ for the modified-Chaplygin closure. The density and pressure fields are regular, but all three configurations have a tensile outer region. The radial coordinate is normalized by the radius of each family.}\label{fig:pressureprofile}
\end{figure}

All 36 matched configurations in the functional-form comparison satisfy Eqs.~\eqref{eq:NEC}--\eqref{eq:DECSEC} and $0<c_r^2\leq1$ on the sampled full profiles, including their endpoints. Nevertheless, every one has $p_t(R)<0$. Figure~\ref{fig:pressureprofile} displays the tangential pressure itself at $1.806\,\Msun$, rather than only $p_t-p_r$. The negative outer stress is therefore visible without inferring it from two plotted quantities. The models may be studied as phenomenological tension-bearing anisotropic matter, but their energy inequalities do not make them conventional positive-pressure neutron-star fluids.

The surface dominant-energy condition provides an additional, closure-independent necessary restriction when $\sslope$ is fixed:
\begin{equation}
 \left|\frac{u_g}{2(1-2u_g)}-\frac{\sslope h_g}{2}\right|\leq1.\label{eq:surfaceDEC}
\end{equation}
For $\sslope=1/2$, the upper surface-stress limit is reached at $u=0.429537$ for FS and $u=0.432292$ for KB. Screening the \emph{entire} modified-Chaplygin profile gives earlier first dominant-energy failures: $u=0.420830$ and $u=0.431780$, respectively. The extremal radii are $r/R=0.844173$ and $0.969432$. The distinction matters: a boundary-only test would overestimate the range satisfying the dominant energy condition.

At the Buchdahl reference value, the FS and KB maps have $\eta=8$ and $\eta=\log9$. Equation~\eqref{eq:surfaceidentity} then gives $p_t(R)/\rhos=1.474747$ and $1.376400$, respectively. Thus neither of these $u=4/9$ configurations passes even the necessary surface dominant-energy test for the chosen surface slope. This exclusion is more elementary than radial stability and is not an application of the isotropic Buchdahl theorem to anisotropic matter.

\section{Radial perturbations and conditional stability}\label{sec:radial}
\subsection{The eigenvalue problem}
Let $\xi(r)e^{i\omega t}$ be the radial Lagrangian displacement, define $\zeta=\xi/r$, and write $\Delta p_r$ for the Lagrangian radial-pressure perturbation. Eulerian perturbations are denoted by $\delta$. We use the anisotropic first-order pulsation system in the conventions of Pretel~\cite{pretel2023radial}, with $e^{2\lambda}=Z^{-1}$ and
\begin{equation}
 \mathcal G=\Gamma_rp_r=(\rho+p_r)c_r^2.\label{eq:adiabatic}
\end{equation}
Using $\mathcal G$ rather than $\Gamma_r$ avoids an artificial divergence at the finite-density, zero-pressure surface. The equations are
\begin{equation}
 \zeta'=-\frac1r\left(3\zeta+\frac{\Delta p_r}{\mathcal G}
                  +\frac{2\sigma\zeta}{\rho+p_r}\right)+\psi'\zeta,\label{eq:radial1}
\end{equation}
\begin{equation}
\begin{aligned}
 (\Delta p_r)'={}&\zeta\biggl[\omega^2e^{2(\lambda-\psi)}(\rho+p_r)r
             -4p_r'-8\pi(\rho+p_r)e^{2\lambda}rp_r\\
 &\qquad\quad+r(\rho+p_r)(\psi')^2
             +2\sigma\left(\frac4r+\psi'\right)+2\sigma'\biggr]
             +2\sigma\zeta'\\
 &-\Delta p_r\left[\psi'+4\pi(\rho+p_r)re^{2\lambda}\right]
             +\frac{2\delta\sigma}{r}.
\end{aligned}\label{eq:radial2}
\end{equation}
The time coordinate is normalized by the exterior matching in Eq.~\eqref{eq:matching}; the eigenvalue is consequently referred to that time coordinate, not to proper time at the centre.

Regularity permits the normalization $\zeta(0)=1$ and requires
\begin{equation}
 \Delta p_r(0)=-3\mathcal G(0).\label{eq:radialcentre}
\end{equation}
The surface is a moving, free radial-traction boundary, with
\begin{equation}
 \Delta p_r(R)=0.\label{eq:radialsurface}
\end{equation}
Equations~\eqref{eq:radial1}--\eqref{eq:radialsurface} specify the bulk differential problem once $\delta\sigma$ has been supplied. In spherical motion the surface normal stays radial, so the traction condition involves the radial principal stress. A nonspherical deformation tilts the normal and couples the traction to tangential stresses. A singular material shell with its own degrees of freedom would require a different surface problem and is not included.

We use two prescriptions:
\begin{equation}
 \begin{aligned}
 \mathrm{E}:&\quad\delta\sigma=0,\\
 \mathrm{L}:&\quad\Delta\sigma=0,
 \qquad\delta\sigma=-\xi\sigma'=-r\zeta\sigma'.
 \end{aligned}\label{eq:closures}
\end{equation}
E freezes the Eulerian bulk anisotropy profile; L transports its value with a material element. They define distinct linear-response models on the same equilibrium background. Neither is derived from a microscopic equation of state or asserted to be preferred. Their role is to expose how much of a claimed stability limit depends on stress transport.

Both prescriptions are centrally regular because $\sigma=O(r^2)$ and $\sigma'=O(r)$. In contrast, setting
\begin{equation}
 \delta\sigma=\left(\frac{p_t'}{p_r'}-1\right)\delta p_r
             =\frac{\sigma'}{p_r'}\delta p_r\label{eq:discardedtangent}
\end{equation}
does not in general preserve central regularity. With $p_r=p_c+p_2r^2+O(r^4)$ and $\sigma=\sigma_2r^2+O(r^4)$, the coefficient tends to $\sigma_2/p_2$, which need not vanish. Since $\delta p_r=\Delta p_r-r\zeta p_r'$ has a finite nonzero central limit for the normalization in Eq.~\eqref{eq:radialcentre}, Eq.~\eqref{eq:discardedtangent} would generally give $\delta\sigma=O(1)$. The term $2\delta\sigma/r$ in Eq.~\eqref{eq:radial2} would then be singular. We do not use that prescription or its numerical zero mode. A background tangent is not, by itself, a valid dynamical constitutive relation.

\begin{proposition}[Ordering of the radial spectra]\label{prop:ELordering}
Consider the E and L prescriptions on the same regular, finite-surface-density equilibrium. Take the equilibrium profiles and the adiabatic coefficient $\mathcal G$ to be continuously differentiable on $(0,R]$, using interior derivatives at the surface. Assume regular central expansions with $\sigma=O(r^2)$. Assume $\rhos{}>0$, $\sslope{}>0$ and $\mathcal G(R)=\rhos{} \sslope{}$, with $Z>0$, $\rho+p_r>0$ and $\mathcal G=(\rho+p_r)c_r^2>0$. Impose central regularity and the free-surface condition $\Delta p_r(R)=0$ in both problems. If $\sigma'(r)\geq0$ throughout $0<r<R$, then $\omega_{n,L}^2\geq\omega_{n,E}^2$ for every radial mode $n=0,1,\ldots$, ordered from the fundamental mode. If $\sigma'(r)\leq0$ throughout, then $\omega_{n,L}^2\leq\omega_{n,E}^2$ for every $n$.
\end{proposition}
Write $W=e^{2(\lambda-\psi)}(\rho+p_r)r$, and let $w$ be the positive weight of the radial problem in Eq.~\eqref{eq:sturm}. The local quantity $K(r)=2\sigma'(r)/W(r)$ bounds the shift $\omega_{n,L}^2-\omega_{n,E}^2$ between its infimum and supremum. The centre value of $K$ is understood as a limit. A sharper bound for the fundamental mode uses its displacement in either prescription. Define $\langle K\rangle_i=\int_0^R w\zeta_{0,i}^2 K\,\dd r/\int_0^R w\zeta_{0,i}^2\,\dd r$, where $i=E,L$. Then
\begin{equation}
 \langle K\rangle_L\ \leq\ \omega_{0,L}^2-\omega_{0,E}^2\ \leq\ \langle K\rangle_E .
 \label{eq:gapbracket}
\end{equation}
Thus an E displacement with a negative weighted gradient establishes that L lowers the fundamental squared frequency. An L displacement with a positive weighted gradient establishes the reverse ordering. Either test requires just one eigenfunction and can succeed when $\sigma'$ changes sign. Appendix~\ref{app:radial} gives the derivation.

\begin{proposition}[Stability over a continuous family of stress laws]\label{prop:transport}
On a regular background with $Z>0$, $\rho+p_r>0$ and $\mathcal G>0$, impose the common centre and surface conditions of Proposition~\ref{prop:ELordering}. Set
$\delta\sigma_\theta=-\theta\xi\sigma'$ with a spatially constant $0\leq\theta\leq1$. At fixed equilibrium the lowest squared frequency satisfies
\begin{equation}
 \omega_0^2(\theta)\geq (1-\theta)\omega_0^2(0)+\theta\omega_0^2(1),
 \qquad
 \min_{0\leq\theta\leq1}\omega_0^2(\theta)=
 \min\{\omega_0^2(0),\omega_0^2(1)\}.\label{eq:transport}
\end{equation}
\end{proposition}
\begin{proof}
The perturbation enters Eq.~\eqref{eq:radial2} linearly. The regular central solution, the surface condition and the positive weight are shared by E and L (Appendix~\ref{app:radial}). For any common normalized trial displacement $v$ the Rayleigh quotient is therefore
$\mathcal R_\theta[v]=(1-\theta)\mathcal R_E[v]+\theta\mathcal R_L[v]$.
Its infimum over $v$ is a concave function of $\theta$, since each trial value is affine. Taking the infimum gives the chord inequality, and both endpoints belong to the parameter interval.
\end{proof}
If either endpoint is unstable, stability throughout the constant-fraction class fails. An intermediate fraction can still be stable. Concavity locates the minimum and leaves the maximum undetermined. For example, at $\eta=0.85$ in the modified-Chaplygin KB model the endpoint chord at $\theta=1/2$ is $0.083530$ in units of $R^{-2}$, while direct collocation gives $0.084372$. The criterion applies to the fundamental mode and to this specified class of bulk transport laws. An independent surface degree of freedom would change the boundary problem.

\subsection{Transport varying with radius}\label{sec:variable}
For a prescribed radial fraction $0\leq\theta(r)\leq1$, keep the same instantaneous linear response $\delta\sigma=-\theta(r)\xi\sigma'$. The endpoints describe a profile held fixed at each areal radius and one carried with the material, respectively. The fraction measures how much of the pre-existing stress contrast a displaced shell carries. Varying it isolates transport while holding the radial adiabatic response fixed. Where $\sigma'=0$, displacement transports no gradient and every member gives $\delta\sigma=0$. On a background with a varying gradient the class quantifies how much this choice alone can affect the restoring force. Label each shell by its equilibrium areal radius $a_0$, held fixed in a Lagrangian variation, and write $\sigma_0(a_0)$ for its equilibrium anisotropy. To first order in the change of areal radius, take
\begin{equation}
\sigma(r,a_0)=\sigma_0(a_0)+(r-a_0)[1-\theta(a_0)]\sigma_0'(a_0).
\end{equation}
Following the shell from $r=a_0$ to $r=a_0+\xi$, this gives $\Delta\sigma=(1-\theta)\xi\sigma_0'$ and hence the stated Eulerian law. Each choice of $\theta$ extends the same equilibrium stress profile to first order. Within these extensions the pressure modulus, inertia and free radial traction stay fixed. Only a multiplication potential changes. A negative minimum eigenvalue identifies a response that destabilizes the star. A positive minimum establishes radial stability for every response in the class.

\paragraph{Comparison with a quasi-local material law.}
Horvat et al.~\cite{horvat2011} give a specific alternative, $\sigma=\alpha p_r b$ with $b=2m/r$ and fixed $\alpha$. Its Eulerian variation at fixed areal radius is
\[
 \delta\sigma=\alpha b\,\Delta p_r
       +\alpha\bigl(p_r\delta b-b\xi p_r'\bigr).
\]
For radial pulsations the $tr$ field equation gives $\delta b=-8\pi r(\rho+p_r)\xi$. At an interior radius a trial displacement can vanish while the shell is compressed, so that $\Delta p_r\ne0$. The quasi-local law then gives $\alpha b\,\Delta p_r$, while every transport fraction gives zero there. Thus the quasi-local response generally lies outside the class. In Eq.~\eqref{eq:radial2} the extra pressure term changes the coefficient of $\Delta p_r$ and hence the integrating factor in Appendix~\ref{app:radial}. A strain-dependent elastic law~\cite{karlovini2004} or a response involving kinematic variables~\cite{luzradial2026} likewise requires its own pulsation operator. An independently moving surface layer would also change the boundary problem.

\begin{proposition}[Least stable response for a radial transport fraction]\label{prop:variable}
On the regular backgrounds of Proposition~\ref{prop:transport}, define $K=2\sigma'/W$ by its finite limiting value at the centre. Among bounded measurable fractions in $[0,1]$, the smallest fundamental eigenvalue is attained at $\theta_-(r)={\bf1}_{\{K(r)<0\}}$. Its value is the lowest eigenvalue of the E operator with the added potential $\min(0,K)$ in the weighted space. Thus testing this one operator is necessary and sufficient for positive fundamental eigenvalues throughout this class.
\end{proposition}
\begin{proof}
Equation~\eqref{eq:radial2} contains $\delta\sigma$ without a derivative. Eliminating $\Delta p_r$ adds $\theta K$ to the E operator in $L^2(w\,\mathrm dr)$ and preserves its Robin boundary condition. For any common trial displacement, the additional term in the Rayleigh numerator is $\int_0^R w\theta K v^2\,\mathrm dr$. Its pointwise minimum is attained by the same $\theta_-$ for every $v$. Minimizing the resulting quotient proves the claim. For smooth $K$, the smooth profiles $\theta_\epsilon=(1-K/\sqrt{K^2+\epsilon^2})/2$ approximate the same lower bound. Write $t=|K|/\sqrt{K^2+\epsilon^2}$. The excess of the smooth potential above $\min(0,K)$, divided by $\epsilon$, is $(t/2)\sqrt{(1-t)/(1+t)}$. Its maximum occurs at $t^2+t=1$, giving $\varphi^{-5/2}/2$ for $\varphi=(1+\sqrt5)/2$. The variational principle gives this same uniform upper bound times $\epsilon$ on the increase in the lowest eigenvalue.
\end{proof}

For the modified-Chaplygin KB model at $\sslope{}=1/2$ and $\eta=0.89$, the frozen E and L values of $\omega_0^2R^2$ are $+0.054212$ and $+0.011818$. The least stable spatial profile gives $-0.008530$ by both shooting and collocation, with a nodeless displacement. Even a smooth profile with $\epsilon R^2=0.01$ has $\omega_0^2R^2<-0.00702$ by the bound above. At $\eta=0.85$ the least value is instead $+0.041425$, so the fundamental mode is stable for every radial fraction in this class. At $\eta=0.89$ a grid of 10,001 radii including the analytic centre and the surface gives $\min(p_t/\rhos)=0.02764$, $\min[1-\max(|p_r|,|p_t|)/\rho]=0.79314$ and $0.31113\le c_r^2\le0.5$. The sampled radial pressure reaches its minimum of zero at the surface. Figure~\ref{fig:variable} shows where the equilibrium stress gradient changes sign. Direct integration gives $\omega_0^2R^2=-0.008041$ for the smooth profile, in agreement with the variational bound.

\subsection{Matched configurations and the first zero modes}
The eigenvalue is written as $\widehat\omega^2=\omega^2R^2$. We bracket roots of the surface residual and retain only the nodeless displacement as the fundamental mode. The two prescriptions in Eq.~\eqref{eq:closures} lead to real, separated radial eigenvalue problems with positive eigenvalue weight under the screened conditions; the reduction is given in Appendix~\ref{app:radial}. Positive $\widehat\omega_0^2$ then denotes radial stability for that specified problem.

Table~\ref{tab:modes} gives the matched modified-Chaplygin results. The KO configuration at $2.000\,\Msun$ has positive fundamental eigenvalues for both prescriptions, although its margin is small for L. At $2.080\,\Msun$, both are negative. The FS and KB matched configurations remain radially stable under both choices. These modes describe radial perturbations with the prescribed stress law. The equilibria still have tensile outer layers.

\begin{table}[!htbp]
\caption{Fundamental radial eigenvalues $\omega_0^2R^2$ for the matched modified-Chaplygin configurations. E and L denote the frozen-Eulerian and frozen-Lagrangian bulk anisotropy prescriptions in Eq.~\eqref{eq:closures}. Every tabulated eigenfunction is nodeless. Positive values establish radial stability only for the stated bulk prescription and free radial-traction boundary condition.}\label{tab:modes}
\centering
\begin{tabular*}{\textwidth}{@{\extracolsep{\fill}}l l r r}
\toprule
$M/\Msun{}$ & Family & E & L \\
\midrule
1.400 & KO & +1.103695 & +0.839732 \\
1.400 & FS & +1.695216 & +1.477040 \\
1.400 & KB & +1.947484 & +1.863911 \\
\midrule
1.806 & KO & +0.433090 & +0.304430 \\
1.806 & FS & +1.241143 & +1.039817 \\
1.806 & KB & +1.520922 & +1.437858 \\
\midrule
2.000 & KO & +0.080450 & +0.014784 \\
2.000 & FS & +1.052573 & +0.861839 \\
2.000 & KB & +1.342171 & +1.260577 \\
\midrule
2.080 & KO & $-0.092371$ & $-0.137437$ \\
2.080 & FS & +0.979533 & +0.793466 \\
2.080 & KB & +1.272575 & +1.191770 \\
\bottomrule
\end{tabular*}
\end{table}

\begin{figure}[!htbp]
\centering\includegraphics[width=119mm]{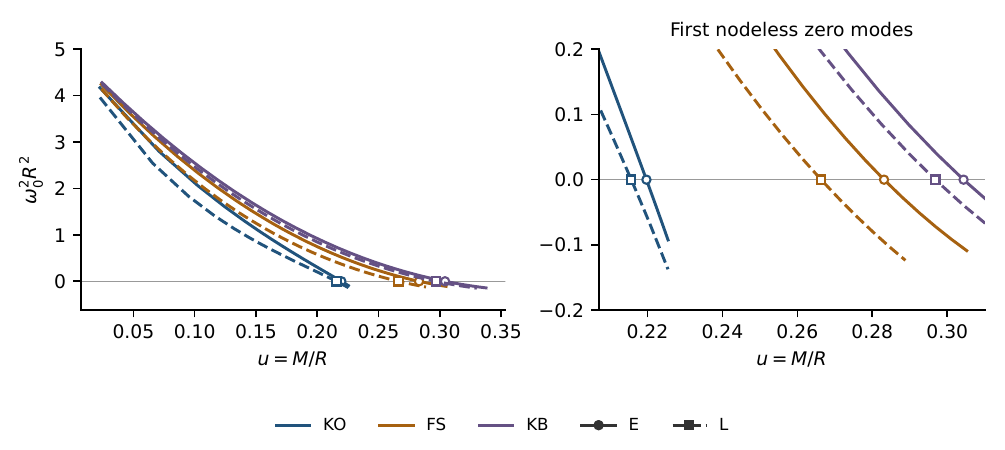}
\caption{Fundamental modes on the connected modified-Chaplygin branches. Colour identifies the geometry. Solid lines and circles denote E, dashed lines and squares denote L. The right panel resolves the six first nodeless zero crossings.}\label{fig:radialbranches}
\end{figure}

The first nodeless zero modes are listed in Table~\ref{tab:zeros}. For KO the two compactness thresholds are $0.219737$ and $0.215689$; for FS they are $0.283131$ and $0.266338$; and for KB they are $0.304348$ and $0.296810$. Figure~\ref{fig:radialbranches} follows each fundamental mode through its first zero. These thresholds all lie below $4/9$, and the KO thresholds lie below its formal $1/4$ asymptote. The corresponding FS and KB masses exceed the matched benchmark range because the adopted surface density is low and their geometrical radii are large. They are limits of the specified mathematical sequences, not predictions of the largest observed neutron-star mass.

\begin{table}[!htbp]
\caption{First nodeless zero modes on the connected low-density modified-Chaplygin branches. These are conditional radial-stability thresholds, not maximum masses implied by a microphysical equation of state. The final column distinguishes a tangentially tensile surface from a nonnegative one at the zero mode.}\label{tab:zeros}
\centering
\begin{tabular*}{\textwidth}{@{\extracolsep{\fill}}l l r r r r r}
\toprule
Family & Stress law & $\eta_0$ & $u_0$ & $M_0/\Msun{}$ & $R_0\,[\mathrm{km}]$ & $p_t(R_0)/\rhos{}$ \\
\midrule
KO & E & 3.630480 & 0.219737 & 2.038975 & 13.7018 & $-0.329124$ \\
KO & L & 3.143155 & 0.215689 & 2.008574 & 13.7509 & $-0.334625$ \\
FS & E & 1.305540 & 0.283131 & 3.656678 & 19.0708 & $-0.088265$ \\
FS & L & 1.139843 & 0.266338 & 3.395694 & 18.8263 & $-0.110048$ \\
KB & E & 0.938273 & 0.304348 & 4.429668 & 21.4917 & +0.042456 \\
KB & L & 0.900469 & 0.296810 & 4.291700 & 21.3511 & +0.030704 \\
\bottomrule
\end{tabular*}
\end{table}

The first FS radial instability occurs before its surface can become non-tensile: $u_0<0.323223$ for both E and L. The FS interval of radial stability connected to the weak-field limit thus ends while the surface is still tensile for either prescription. The analogous exclusion is stronger for KO, where Proposition~\ref{prop:KO} already rules out a non-tensile surface at any finite $\eta$ for this surface slope. KB differs: its surface becomes non-tensile at $u=0.270556$, before either first radial zero mode. The surface criterion alone does not prove interior pressure positivity, but it makes clear why the three families cannot be assigned the same physical interpretation merely because their formal compactness limits are similar.

A zero-frequency shooting residual can also vanish for an overtone. In the FS scan, later zero-frequency roots occur at $\eta=4.097864$ for E and $\eta=4.352844$ for L. Their displacements have one interior node. They are therefore not a recovery of fundamental-mode stability. The thresholds delimit the stable interval reached from the weak-field limit. A separate stable interval at higher central density would require its own test.

\subsection{A positive-stress Krori--Barua example}
At $\eta=0.85$ with the modified-Chaplygin relation and $\sslope{}=1/2$, the KB map gives $u=0.286292534$. A scan of 50,001 radii, including the analytic centre and the surface, located the smallest $p_t/\rhos{}$ at the surface ($0.016676249$). Locally refining the interior minimum of $1-\max(|p_r|,|p_t|)/\rho$ gives $0.802311755$ at $x\simeq0.5354$. The radial pressure decreases to its prescribed zero at $x=1$ and $0.31489\leq c_r^2\leq0.5$. Shooting and an independently coded boundary-value solver give $\omega_0^2R^2=0.10611802$ (E) and $0.06094190$ (L), both nodeless.

At 25 distinct values of $\eta$ from 0.780 to 0.900 in steps of 0.005, the sampled principal pressures were nonnegative to numerical precision, the energy inequalities held, and both fundamental eigenvalues were positive. At each parameter we included the centre and the surface, checked 50,001 radii, and refined interior minima. The lower surface-stress zero occurs at $\eta\simeq0.77894862$ and the first L zero at $\eta\simeq0.90046860$, where E remains positive. These boundary values identify different limiting conditions. The interior scan supplies numerical evidence between them. It establishes neither a continuous-domain bound nor stability against nonradial disturbances.

\subsection{A sign test for the fundamental-mode shift}\label{sec:boundscheck}
At $2.08\,\Msun{}$ the KO anisotropy gradient takes both signs for each radial equation of state. Its extrema alone therefore allow either ordering. Table~\ref{tab:bracket} shows that the weighted bounds distinguish all three cases and reverse sign between the modified-Chaplygin and linear closures. The geometry, surface density and surface slope are fixed in this comparison. All three KO backgrounds have a tensile outer region. The last row shows that a sign-changing gradient also admits a definite ordering on the positive-tangential-pressure KB background described above.
\begin{table}[!htbp]
\caption{Variational bounds and the directly calculated fundamental-mode shift. All three columns are multiplied by $R^2$. The KO models have $M=2.08\,\Msun{}$. The KB model has $\eta=0.85$. The signs refer to L relative to E on the same equilibrium. Values are rounded.}\label{tab:bracket}
\centering
\begin{tabular}{llrrr}
\toprule
Family & Radial EOS & $R^2\langle K\rangle_L$ & $R^2(\omega_{0,L}^2-\omega_{0,E}^2)$ & $R^2\langle K\rangle_E$ \\
\midrule
KO & Modified Chaplygin & $-0.06025$ & $-0.04507$ & $-0.03031$ \\
KO & Linear & $+0.22837$ & $+0.22933$ & $+0.23026$ \\
KO & Shifted polytrope & $+0.46605$ & $+0.46871$ & $+0.47136$ \\
KB & Modified Chaplygin & $-0.04851$ & $-0.04518$ & $-0.04178$ \\
\bottomrule
\end{tabular}
\end{table}

Across the 36 matched backgrounds (three geometries, three radial equations of state and four masses), the computed weighted bounds lie on the same side of zero in every case. In 15 of these backgrounds the radial grid samples both signs of $\sigma'$. We evaluated the two integrals using the nodeless collocation eigenfunctions and Simpson quadrature. Increasing the uniform integration grid from 2,001 to 8,001 points changed each dimensionless weighted bound by less than $2\times10^{-7}$. These are numerical evaluations of Eq.~\eqref{eq:gapbracket} on the specified models.

\section{Changing the functional form of the radial equation of state}\label{sec:eoscomparison}
Equation~\eqref{eq:eos} permits a controlled test that a modified-Chaplygin stiffness scan cannot provide. The three closures have the same $\rhos$, the same zero of $p_r$ and the same surface derivative, but their interior stiffnesses differ. At a fixed density above the surface, the linear and shifted-polytropic pressures exceed the modified-Chaplygin pressure for the selected parameters. Every term affected by this change is recomputed: $p_r$, $p_r'$, $\psi$, $p_t$, the radial-pulsation coefficients, the rotational source and the tidal diagnostic.

\begin{figure}[!htbp]
\centering\includegraphics[width=119mm]{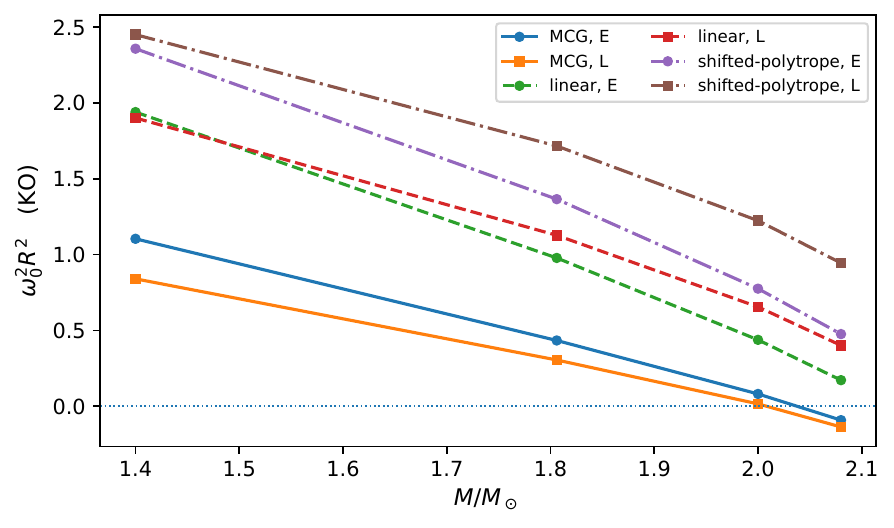}
\caption{KO fundamental radial eigenvalues for the three radial closures at the four matched masses. Circles denote E and squares denote L. Lines join the computed benchmarks. The geometric mass--radius relation and tangential surface stress are unchanged, but the sign of the high-mass mode depends on the radial EOS functional form.}\label{fig:eosstability}
\end{figure}

Table~\ref{tab:eosresults} reports the $2.08\,\Msun$ comparison. The geometric entries remain those in Table~\ref{tab:matched}. Here $I=J/\Omega$ is obtained from the first-order frame-dragging equation with source $\rho+p_t$ (Appendix~\ref{sec:rotation}). The moments of inertia retain the same inter-family ordering, but the KO radial-stability classification changes. Its modified-Chaplygin eigenvalues are negative under both E and L. The linear closure instead gives $\widehat\omega_{0,E}^2=0.171326$ and $\widehat\omega_{0,L}^2=0.400653$, while the shifted polytrope gives $0.475295$ and $0.944004$. Figure~\ref{fig:eosstability} shows the matched KO values across the four masses; the lines connect computed benchmarks and are not a separately fitted stability curve.

\begin{table}[!htbp]
\caption{Functional-form comparison at $M=2.08\,\Msun{}$, with $\rhos{}$ and $\sslope{}=1/2$ fixed. The shifted-polytropic index is $\gamma=6/5$. Radii and compactnesses are those in Table~\ref{tab:matched}; they are not refitted. All nine models satisfy the screened energy inequalities and $0<c_r^2\leq1$, but all have tangential surface tension. The change of sign of the KO modes shows that radial stability is not invariant under this EOS replacement.}\label{tab:eosresults}
\centering
\begin{tabular*}{\textwidth}{@{\extracolsep{\fill}}l l r r r r}
\toprule
Radial closure & Family & $\max c_r^2$ & $I\,[10^{45}\,\mathrm{g\,cm^2}]$ & $\omega_{0,E}^2R^2$ & $\omega_{0,L}^2R^2$ \\
\midrule
Modified Chaplygin & KO & 0.500000 & 2.847621 & $-0.092371$ & $-0.137437$ \\
Modified Chaplygin & FS & 0.500000 & 5.119527 & +0.979533 & +0.793466 \\
Modified Chaplygin & KB & 0.500000 & 5.904233 & +1.272575 & +1.191770 \\
Linear & KO & 0.500000 & 2.729086 & +0.171326 & +0.400653 \\
Linear & FS & 0.500000 & 5.065054 & +1.516229 & +1.388067 \\
Linear & KB & 0.500000 & 5.884789 & +1.644681 & +1.578752 \\
Shifted polytrope & KO & 0.956319 & 2.677478 & +0.475295 & +0.944004 \\
Shifted polytrope & FS & 0.578706 & 5.050945 & +1.695431 & +1.590386 \\
Shifted polytrope & KB & 0.536077 & 5.880352 & +1.741276 & +1.679912 \\
\bottomrule
\end{tabular*}
\end{table}

This result answers the functional-form question in two different ways. The compactness maps and the surface-stress identity are unchanged by construction when their controlling surface data are held fixed. The radial spectrum is not invariant, and a stability limit obtained for one radial EOS cannot be carried over to another. Even the relative placement of E and L is not universal: L has the lower KO eigenvalue for the modified-Chaplygin closure but the higher one for the two alternative closures at $2.08\,\Msun$. Two stress prescriptions should therefore not be interpreted as a fixed uncertainty band whose ordering is preserved under all material changes.

The tangential surface tensions are identical in this experiment, because Eq.~\eqref{eq:surfaceidentity} depends only on $\rhos$, $\sslope$ and the geometric map. Thus changing the interior radial stiffness can stabilize a mode without removing the surface-stress obstruction. A change of radial stability alone therefore tells us little about the sign of the surface stress. The calculations establish neither a universal tidal hierarchy for all anisotropic matter nor EOS-independent stability of a given metric family.

The KO models illustrate the limit of the sign test in Appendix~\ref{app:radial}. At $2.08\,\Msun$, the analytic anisotropy derivative changes sign at $x\simeq0.2041$ and 0.5820 for the modified-Chaplygin closure, at 0.2370 for the linear closure and at 0.2246 for the shifted polytrope. All three profiles contain positive and negative gradients. The change in the E/L ordering in the matched cases is consequently a result of solving the eigenproblems. The sign-definite comparison alone does not predict it.

\section{Physical interpretation and observational context}\label{sec:interpretation}
\subsection{Material assumptions}
With a prescribed density profile, changing $p_r(\rho)$ at fixed $\rhos$ changes the tangential stress required by Eq.~\eqref{eq:ptreconstruct}, while the same mass--radius curve follows from the metric. In a sequence generated from a specified material equation of state, the pressure law also determines the density profile~\cite{lattimer2001neutron,lattimer2016equation}. Across a sequence the stars share a geometry prescription and a radial equation of state. The reconstructed tangential stress and the shell-labelled extension in Section~\ref{sec:variable} are obtained separately on each equilibrium. Establishing that the entire sequence represents one material requires a constitutive law for both principal stresses and their response to perturbations. Our stability tests apply to linear radial motion about one equilibrium. Nonlinear evolution requires a material evolution law and a moving-boundary treatment~\cite{becerra2026}, and nonspherical motion admits additional instabilities~\cite{lau2024}.

\subsection{Which masses can share one surface density?}\label{sec:massspan}
Consider two stars in the interval of radial stability connected to the weak-field limit, with the same radial pressure law, $\sslope{}=1/2$ and surface density. Require nonnegative tangential pressure at the surface and a positive fundamental eigenvalue for every constant $\theta$ in Proposition~\ref{prop:transport}. The mass span below belongs to the subset that satisfies both tests. A star with a specified material response needs stability under that response alone. A configuration outside the subset can therefore be stable for its own material law. Additional interior stress, causality or nonradial stability requirements can further narrow the retained set. The three radial laws in Eq.~\eqref{eq:eos} share only the specified surface data. Each law is tested separately.

\begin{table}[!htbp]
\caption{First nodeless neutral modes in compactness $u=GM/(Rc^2)$ for E and L. The FS surface becomes non-tensile at $u=0.323223$, above all its listed modes. In KB it becomes non-tensile at $u_-=0.270556$. The smaller KB neutral compactness $u_+$ is the open upper edge for stability throughout the transport interpolation. The last column gives the supremum of the two-star mass ratio at fixed surface density.}\label{tab:massspan}
\centering
\begin{tabular}{lrrrrr}
\toprule
 & \multicolumn{2}{c}{Finch--Skea} & \multicolumn{2}{c}{Krori--Barua} & KB mass ratio\\
\cmidrule(lr){2-3}\cmidrule(lr){4-5}
Radial law & $u_{0,E}$ & $u_{0,L}$ & $u_{0,E}$ & $u_{0,L}$ & supremum\\
\midrule
Modified Chaplygin & 0.283131 & 0.266338 & 0.304348 & 0.296810 & 1.1270\\
Linear             & 0.307567 & 0.303945 & 0.326377 & 0.324796 & 1.2604\\
Shifted polytrope  & 0.316785 & 0.317144 & 0.332657 & 0.332820 & 1.2972\\
\bottomrule
\end{tabular}
\end{table}

The FS branch reaches its first radial zero before its surface is non-tensile for all three radial laws. KO is excluded by its surface stress at this slope. For KB, the lower end $\eta_-=0.778949$ follows from the surface condition. The upper end $\eta_+$ is the earlier of the two neutral points. For the modified-Chaplygin, linear and shifted-polytropic laws, respectively, it is $0.900469$, $1.048654$ and $1.094563$. L supplies the first zero for the first two closures and E for the shifted polytrope (Table~\ref{tab:massspan}).

In KB, Eq.~\eqref{eq:geometrymaps} reduces to
\begin{equation}
 M\sqrt{8\pi\rhos{}}=F(\eta)
 =\tfrac12(1-e^{-\eta})\sqrt{1+(2\eta-1)e^{-\eta}} .
 \label{eq:massspan}
\end{equation}
Both factors increase on the relevant intervals because the derivative of the radicand is $(3-2\eta)e^{-\eta}>0$ up to $\eta=3/2$. For two masses $M_H\geq M_L$ on one such branch,
\begin{equation}
 1\leq M_H/M_L < F(\eta_+)/F(\eta_-) .
\end{equation}
The strict inequality excludes a neutral endpoint. The surface density is that of the exposed self-bound fluid. Adding a crust with a separate density scale or a material interface changes the boundary problem and requires a new mass-span calculation. These intervals refer to stability for all spatially constant transport fractions. Requiring stability for all radial fractions in Proposition~\ref{prop:variable} can only reduce the mass span. This ratio removes the free density scale before comparison with observations.

Radio timing gives $2.08\pm0.07\,\Msun{}$ for PSR J0740+6620~\cite{fonseca2021} and $1.418\pm0.044\,\Msun{}$ for PSR J0437$-$4715~\cite{reardon2024}. Their central ratio is 1.467. Even taking the lower quoted mass of J0740 and upper quoted mass of J0437 gives $2.01/1.462=1.375$, above the largest supremum in Table~\ref{tab:massspan}. This latter comparison uses the corners of the individual quoted intervals and carries no joint credibility assignment. Under the static identification, a common density cannot put both nominal masses on any one of the three KB branches that pass the surface and transport tests. The comparison uses no measured radius. Second-order rotational changes to the gravitational masses have not been computed. To reach the central ratio even the widest static span would have to increase by about 13 per cent. Allowing different surface densities, radial laws or required stress responses for the two objects changes the hypothesis being tested.

\paragraph{Sensitivity to the surface slope of the radial equation of state.}
We repeated the KB calculation at six values of $\sslope{}$, including the linear bag-model slope $1/3$. At each value we located the first nonnegative tangential surface pressure and the first nodeless E and L zeros, holding $\gamma=6/5$ for the shifted polytrope. Table~\ref{tab:slopes} gives the resulting suprema. In each nonempty interval $F(\eta)$ is increasing since $\eta<3/2$. At $\sslope{}=0.45$ the linear and shifted-polytropic sequences span the central timing ratio. At $\sslope{}=0.40$ all three span it.

A pair at $\sslope{}=0.45$ illustrates how the common scale is fixed. Take $\eta_L=0.635$ and fix $\rhos{}=5.73060\times10^{-4}\ \mathrm{km}^{-2}$ using the $1.418\,\Msun{}$ timing mass. Then $\eta_H=0.996028$ gives $2.080\,\Msun{}$ on the same sequence. Both configurations have positive tangential pressures on a 10,001-point radial grid. For the lighter star the least $\omega_0^2R^2$ over all radial fractions is $0.65810$ (linear) and $0.74214$ (shifted polytrope). For the heavier star the values are $0.00250$ and $0.05026$, respectively. Independent shooting and collocation give the same signs, including the small margin for the linear law. Their static radii are $8.91$ and $9.74$ km. Both fall below the corresponding 16th-percentile equatorial radii in the two releases considered below ($10.73$ and $11.61$ km).

The surface condition gives an upper bound on each radius at these fixed masses, for any common scale. At $\sslope{}=0.45$ it requires $\eta_L\geq0.6288803$. On the retained branches $F$ and $u$ increase, so $F(\eta_H)=(2.080/1.418) F(\eta_L)$ gives $\eta_H\geq0.9831373$ to the quoted precision. Evaluating $R_i=GM_i/(c^2u_i)$ at the limiting parameters gives maximum static radii of $8.9709$ and $9.8148$ km. Even at these maxima both radii are below the two quoted marginal percentiles. This comparison fixes the timing masses at their central values, uses a common self-bound density scale and treats the equatorial radii as static proxies. A statistical exclusion would require a likelihood in the joint mass--radius variables and a rotating model.

\begin{table}[!htbp]
\centering
\caption{Static KB mass-ratio suprema for nonnegative surface pressure in the stability interval connected to the weak-field limit. Each entry gives the value for stability under all spatially constant fractions, followed in parentheses by the value for all radial fractions. A dash means the first neutral mode precedes the surface threshold. The central timing ratio is 1.467.}\label{tab:slopes}
\begin{tabular}{lrrr}\toprule
$\sslope{}$ & Modified Chaplygin & Linear & Shifted polytrope \\ \midrule
$1/3$ & 5.602 (5.520) & 6.301 (6.301) & 6.495 (6.495) \\
0.40 & 1.814 (1.766) & 2.017 (2.010) & 2.072 (2.071) \\
0.45 & 1.336 (1.310) & 1.496 (1.483) & 1.534 (1.529) \\
0.50 & 1.127 (1.109) & 1.260 (1.250) & 1.297 (1.287) \\
0.55 & 1.014 (1.001) & 1.128 (1.121) & 1.160 (1.154) \\
0.60 & --- & 1.047 (1.042) & 1.076 (1.072) \\
\bottomrule
\end{tabular}
\end{table}

At $\sslope{}=1/2$ the modified-Chaplygin upper endpoint decreases from $\eta=0.900469$ for uniform transport to $0.882778$ for arbitrary radial fractions. Table~\ref{tab:slopes} gives both sets of thresholds in mass ratio. Within $0.40<\sslope{}<0.50$, solving the uniform-transport mass-span equation for the nominal ratio yields crossings at $0.43110$, $0.45478$ and $0.46100$ in order of the three radial laws. These are local numerical roots. The FS outcome also changes with slope: at $\sslope{}=1/3$ its surface becomes non-tensile at $u=0.25$. The first E and L neutral compactnesses are $(0.25038,0.24104)$, $(0.28045,0.28154)$ and $(0.29108,0.29581)$. The modified-Chaplygin branch loses stability under L before the surface threshold, whereas the two other branches retain an interval stable under all uniform fractions.

\subsection{Compactness in two public pulse-profile analyses}
For a separate check on individual stars, we use the paired samples of gravitational mass $M_i$ and equatorial circumferential radius $R_{{\rm eq},i}$ in the headline NICER analysis of PSR J0437$-$4715 by Choudhury et al.~\cite{choudhury24,dcdata} and the joint NICER and XMM-Newton analysis of PSR J0740+6620 by Salmi et al.~\cite{salmi24,tsdata}. For each sample define $u_i=1.47662504(M_i/\Msun{})/(R_{{\rm eq},i}/{\rm km})$. The weight inside a model interval is
\begin{equation}
  f=\frac{\sum_i w_i\,{\bf 1}[u_-\leq u_i<u_+]}{\sum_i w_i}.
\end{equation}
Placing a $2.08\,\Msun{}$ star in the modified-Chaplygin uniform-transport window at $\sslope{}=1/2$ requires a surface density of about 293--372 $\mathrm{MeV\,fm^{-3}}$ and a static radius of 10.35--11.35 km. The neutral endpoint is excluded. The paired draws preserve the mass--radius correlation of each release. The resulting central 68 per cent compactness intervals are $[0.1704,0.1944]$ and $[0.2231,0.2629]$, respectively. At $\sslope{}=1/2$ each window retains about 6.2 per cent of the J0740 posterior weight, for both uniform and radially varying transport. Most retained samples already lie in the narrowest window. For J0437 the retained weight in each window lies below the resolution of the equal-weight draws. We processed 619,729 weighted J0437 rows and 1,137,394 weighted J0740 rows. The resampled equal-weight files supplied with the same analyses give zero retained draws out of 218,553 for J0437 and about 6.2 per cent of 379,669 draws for J0740.

\begin{figure}[!htbp]
\centering\includegraphics[width=.76\linewidth]{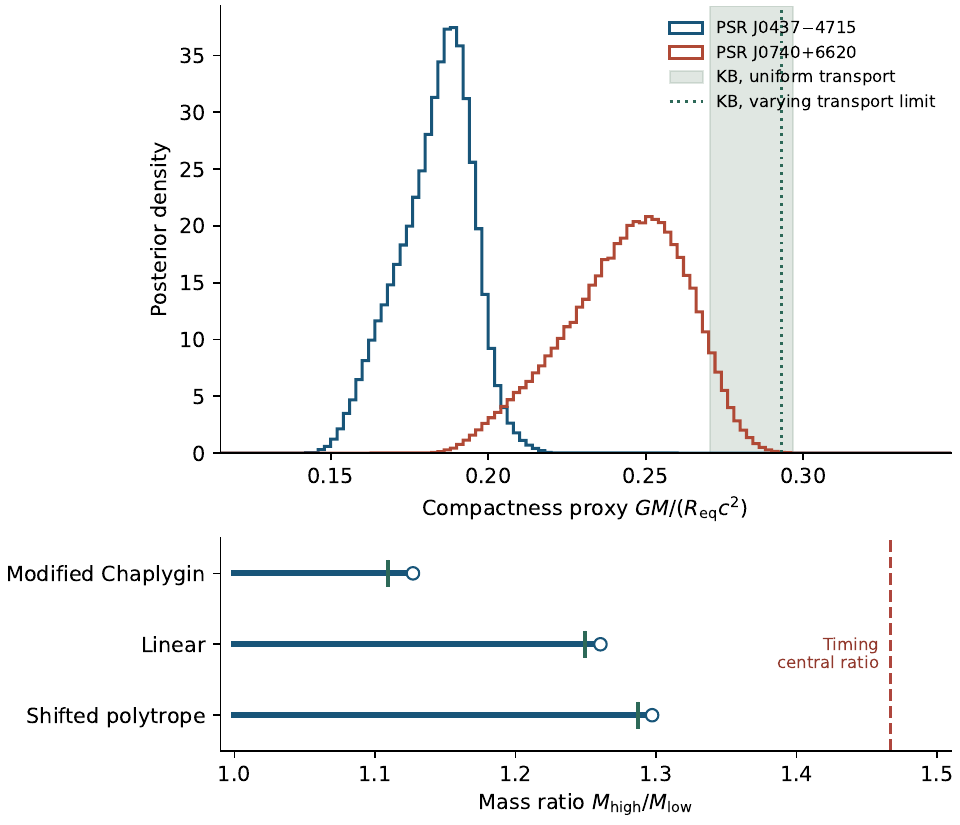}
\caption{Upper panel: compactness from paired mass and equatorial-radius samples in the two headline analyses. Shading marks the modified-Chaplygin uniform-fraction KB window. The dotted line gives its upper edge for radial transport. Lower panel: mass ratios permitted by the surface and radial tests on each static KB sequence. Open circles mark the uniform-fraction neutral endpoints and vertical ticks the radial-fraction endpoints. The dashed line uses radio timing alone. The panels describe different comparisons of the same objects.}\label{fig:massspan}
\end{figure}

The sample fractions describe the published pulse-profile posteriors under their respective priors, atmosphere and hot-spot assumptions. We use a rotating star's equatorial radius as a proxy for the static areal radius. At the observed spins of about 174 and 347 Hz~\cite{choudhury24,salmi24}, the dimensionless rotation parameter $\Omega^2R^3/(GM)$ evaluated at the two static radius ceilings is 0.0046 and 0.016, respectively. It sets a scale for second-order effects. Obtaining either radius shift requires solving for the rotating figure. The first-order moment of inertia alone supplies no such correction. The published analyses also use informative radio mass priors. Multiplying their weights by the timing result would count that information twice. No model likelihood or odds follow from these fractions. Other analyses of J0740~\cite{riley2021j0740,miller2021radius,dittmann2024} and J0437~\cite{miller26} give different radius distributions. Figure~\ref{fig:massspan} identifies which conclusions depend on the X-ray radius analysis and which follow from the static mass span.

Moment-of-inertia measurements and tidal signatures in gravitational waves could test a fully specified material model~\cite{lschutz,biswas,lackey,delpozzo,de2018,pnig,flanagan2008constraining,read2009constraints}. Multimessenger analyses also use nuclear information~\cite{chatziioannou2020neutron,fatt}, and pulse-profile constraints are available for PSR J0030+0451~\cite{miller19}. We use none of the tidal values in Appendix~\ref{sec:tidal} as observational inputs. That calculation quantifies the sensitivity of a diagnostic operator to surface matching. An anisotropic tidal prediction requires an additional quadrupolar material law~\cite{yagi2015anisotropic,rincon2024tidal,jyothilakshmi2025universal}. Dark-matter admixtures~\cite{maur26} would also change the assumed material model.

The equilibrium equations admit an exact rescaling. At fixed $\eta$, $\sslope$, EOS functional form and $\gamma$, changing the common surface density gives
\begin{equation}
 R,M\propto\rhos^{-1/2},\qquad I\propto\rhos^{-3/2},\qquad
 u,\ \frac{I}{M^3},\ \omega^2R^2,\ \Lambda_{\diag}\ \hbox{unchanged}.\label{eq:scaling}
\end{equation}
Rescaling $\rhos$ can move a family in the dimensional mass--radius plane, but it does not remove a dimensionless surface-stress obstruction or change a mode sign at fixed $\eta$. Moreover, maintaining a fixed physical mass while rescaling $\rhos$ requires a different $\eta$. A favorable mass--radius point obtained by rescaling is therefore not a demonstration that the other physical requirements have been met.

\section{Numerical implementation and verification}\label{sec:numerics}
ChatGPT assisted with the derivations and computational implementation. Gemini was used to examine the variational argument and to suggest tests of sensitivity to the surface derivative and the radial transport profile. We checked the calculations against analytic limits, a separate implementation of the field equations, and radial eigenvalues obtained by shooting and collocation.

The background equations are evaluated analytically in the coordinate $x=r/R$. The numerical variables are $D=R^2\rho$, $P=R^2p_r$ and $S=R^2\sigma$; the pressure perturbation is similarly scaled by $R^2$. The temporal potential is reconstructed from an integrated analytic derivative, with its surface normalization imposed exactly. Near the KB centre, Taylor expansions are used to avoid cancellation in $(1-e^{-\chi})/\chi$. The geometrized solar mass used for conversion is $1.47662504$ km.

The matched benchmark calculations use 4001 background nodes and an eighth-order explicit adaptive integration method, with radial relative tolerance $2\times10^{-9}$ and a maximum step $1/180$ in $x$. Rotation and the tidal diagnostic use relative tolerance $2\times10^{-10}$. The smooth response curves and radial branch scans use 2001 background nodes; zero-mode refinement uses 4001. The centre is approached from $x=10^{-5}$ with regular leading-order data. Root brackets are located before applying a scalar root finder, and every retained radial eigenfunction is checked for nodes. The interval for a first zero mode is tracked along the low-density branch; later zero-frequency roots are classified by their node counts.

We varied the background grid, starting radius, integration tolerances and maximum step. We also solved the same equations by boundary-value collocation. At the $2.08\,\Msun$ test points, all six shooting--collocation differences in $\omega_0^2R^2$ are below $10^{-10}$, and the tested resolution changes are below $4\times10^{-10}$. Table~\ref{tab:verification} gives the comparison for each geometry and stress prescription.

\begin{table}[!htbp]
\caption{Independent boundary-value collocation check at $M=2.08\,\Msun{}$ for the modified-Chaplygin closure. The difference is the absolute difference between two numerical solutions of the same stated differential problem, not an estimate of constitutive uncertainty. Displacement nodes are counted in the open stellar interior.}\label{tab:verification}
\centering
\begin{tabular*}{\textwidth}{@{\extracolsep{\fill}}l l r r r r}
\toprule
Family & Stress law & Shooting & Collocation & Absolute difference & Nodes \\
\midrule
KO & E & $-0.092371290$ & $-0.092371290$ & $8.99\times10^{-12}$ & 0 \\
KO & L & $-0.137437282$ & $-0.137437282$ & $7.82\times10^{-12}$ & 0 \\
FS & E & +0.979532917 & +0.979532917 & $4.00\times10^{-12}$ & 0 \\
FS & L & +0.793466429 & +0.793466429 & $3.86\times10^{-12}$ & 0 \\
KB & E & +1.272575494 & +1.272575494 & $3.25\times10^{-12}$ & 0 \\
KB & L & +1.191769948 & +1.191769948 & $2.84\times10^{-12}$ & 0 \\
\bottomrule
\end{tabular*}
\end{table}

For the eighteen KB surface-slope and EOS pairs in Table~\ref{tab:slopes}, zero-frequency shooting and an independent collocation implementation agree to $1.7\times10^{-11}$ in $|\omega_0^2R^2|$ at all thirty-six E and L neutral points. For the varying-fraction test we used the continuous coefficient obtained from $\theta_-\sigma'$. The two field implementations agree within $3\times10^{-10}$ in $\omega_0^2R^2$ at $\eta=0.80,0.85,0.89$.

We integrate the radial system using DOP853 with scalar absolute tolerance $10^{-3}$ times the specified relative tolerance. The bracketed eigenvalue search uses Brent's method with absolute tolerance $2\times10^{-10}$ and relative tolerance $2\times10^{-11}$. For first zero modes the code solves the zero-frequency residual directly in $\eta$ with relative integration tolerance $2\times10^{-10}$, maximum step $1/250$ and absolute parameter tolerance $2\times10^{-11}$. The Table~\ref{tab:verification} collocation check starts with 501 mesh points and the shooting solution as its initial estimate, with a residual tolerance of $10^{-8}$ and a cap of 25,000 mesh points. The unrounded archived shooting and collocation roots differ by $2.84\times10^{-12}$ to $8.99\times10^{-12}$. These are measured differences between solvers that share the same right-hand side. A separate implementation of the field equations and collocation residuals, started without a shooting eigenfunction, gives a largest absolute difference of $1.51\times10^{-10}$ in $\omega_0^2R^2$ over the 72 matched eigenvalues. The two calculations agree in sign for every case.

A near-neutral test on the KO L branch at $2.000\,\Msun$ gives $\omega_0^2 R^2=0.0147844860$. Changing one control at a time (2,001 or 8,001 background nodes, centre start $10^{-6}$, relative tolerance $2\times10^{-11}$, or step limit $1/360$) reproduced the eigenvalue to the digits shown. A separate search for the neutral point gave $\eta=3.143155$ at all these settings. Each retained displacement was nodeless. The settings and unrounded results are in \nolinkurl{near_neutral_KO_L.csv}. The reference calculations used Python 3.13.5, NumPy 2.3.5 and SciPy 1.17.0.

For Table~\ref{tab:massspan} we independently traced the zero-frequency surface-pressure residual from $\eta=0.01$, sampling $0.025$, $0.05$ and then $0.10,0.15,\ldots$ until the first change of sign. Refining each bracket with a smaller integration step gives twelve neutral points. At each point an independently implemented collocation problem, initialized without the shooting displacement, gives a nodeless mode and $|\omega_0^2 R^2|<2\times10^{-11}$. In the KB example at $\eta=0.85$ direct collocation at $\theta=1/4,1/2,3/4$ verifies the predicted lower chord at all three values. Equation~\eqref{eq:transport} supplies the result for the full interval.

We checked all 18 radial-fraction upper edges in Table~\ref{tab:slopes} by nodeless collocation, computing the background fields in a separate implementation. The largest absolute collocation residual in $\omega_0^2R^2$ was $1.1\times10^{-8}$. Further checks include the mass integral, the rotational flux--volume identity, the analytic surface stresses, and the weak-field limits $I/(MR^2)\to2/5$, $k_{2,\diag}^{(J)}\to3/4$ and $\omega_0^2R^2\to\sslope\pi^2$. The latter follows from the radial acoustic problem for the limiting uniform-density, finite-sound-speed sphere.

\section{Conclusions}\label{sec:conclusion}
Stability under both uniform transport laws is sufficient for every constant mixture of them. Allowing the fraction to vary between shells changes the test. The minimum fundamental squared frequency within this transport class is the lowest eigenvalue of the frozen-Eulerian operator with the potential $\min(0,K)$ added, where $K$ has the sign of the equilibrium anisotropy gradient. In the modified-Chaplygin KB star at $\eta=0.85$ even this least stable response has a positive fundamental mode. At $\eta=0.89$ both uniform endpoints remain stable, but a smooth spatially varying law gives a negative fundamental mode. To decide which response applies to a given material, one must specify its constitutive law.

The surface pressure gives a separate constraint. In KO geometry a surface slope of the radial equation of state of at least $1/4$ requires tangential tension. At $\sslope=1/2$ the FS configurations reach their first nodeless neutral mode before reaching a non-tensile surface for all three radial laws. The KB families allow both nonnegative surface pressure and radial stability over finite intervals. These physical requirements restrict each family more strongly than its formal compactness limit.

For two stars on the same bare, static KB sequence the common surface-density scale cancels from their mass ratio. Within the interval of stability connected to the weak-field limit at $\sslope=1/2$, the largest mass-ratio supremum is 1.297 when stability is required for every uniform fraction and 1.287 when it is required for every radial fraction, compared with the central timing ratio of 1.467. At $\sslope=0.45$ the linear and shifted-polytropic laws permit the timing ratio even under the latter requirement. At the two central masses, however, both static radius bounds lie below the 16th percentiles in the selected pulse-profile analyses. Extending this comparison to a statistical test would require rotating models and a joint treatment of mass and radius.

\section*{Author contributions}
Both authors conceived the study. Nihar Deshpande carried out the formal analysis, validated the results and wrote the original draft. D. M. Pandya developed the methodology, supervised the study, prepared the figures and reviewed and edited the manuscript.

\section*{Data availability}
The public mass--radius samples are archived by Choudhury et al.~\cite{dcdata} and Salmi et al.~\cite{tsdata}. The supplementary file \nolinkurl{Numerical-results-v1.2.xlsx} contains the stellar profiles, unrounded radial-mode comparisons, convergence tests, neutral points and posterior summaries.

\section*{Acknowledgments}
\noindent\textbf{AI use disclosure.}
OpenAI ChatGPT assisted with scientific drafting, mathematical and computational development, and code checking. Google Gemini assisted with the mathematical review and suggested sensitivity tests, and we checked radial-mode eigenvalues by comparing shooting and collocation solutions. The authors retain full responsibility for the content, results, and conclusions.

\FloatBarrier
\appendix
\numberwithin{equation}{section}
% Unique PDF destinations after the appendix equation-counter reset.
\renewcommand{\theHequation}{appendix.\Alph{section}.\arabic{equation}}
\section{Central expansions, geometric scaling and surface bounds}\label{app:geometry}
The density shapes in Table~\ref{tab:geometry} have the expansions
\begin{align}
 f_{\rm KO}(\chi)&=3-10\chi+28\chi^2+O(\chi^3),\label{eq:fKOseries}\\
 f_{\rm FS}(\chi)&=3-5\chi+7\chi^2+O(\chi^3),\label{eq:fFSseries}\\
 f_{\rm KB}(\chi)&=3-\frac52\chi+\frac76\chi^2+O(\chi^3).\label{eq:fKBseries}
\end{align}
All three therefore satisfy $\rho'(0)=0$ and $\rho_c=3a/(8\pi)$. For a differentiable radial EOS, write $\rho=\rho_c+\rho_2r^2+O(r^4)$ and $p_r=p_c+p_2r^2+O(r^4)$, with $p_2=c_{r,c}^2\rho_2$. Equation~\eqref{eq:psiprime} gives
\begin{equation}
 \psi'=b_\psi r+O(r^3),\qquad
 b_\psi=4\pi\left(p_c+\frac{\rho_c}{3}\right).\label{eq:psicentre}
\end{equation}
The leading anisotropy is
\begin{equation}
 \sigma=\sigma_2r^2+O(r^4),\qquad
 \sigma_2=p_2+\frac12(\rho_c+p_c)b_\psi.\label{eq:sigmacentre}
\end{equation}
Regular equilibrium anisotropy thus follows directly from the construction. Its perturbation is a separate condition, as the counterexample in Eq.~\eqref{eq:discardedtangent} shows.

The surface identity follows without a central expansion. At $r=R$, $p_r'=\sslope\rho'(R)$ and $R\psi'(R)=u/(1-2u)$. Substitution into Eq.~\eqref{eq:ptreconstruct} yields Eq.~\eqref{eq:surfaceidentity}. For a shape $f(\chi)=3-b_g\chi+O(\chi^2)$, its weak-field form is
\begin{equation}
 \frac{p_t(R)}{\rhos}
 =\eta\left(\frac14-\frac{\sslope b_g}{3}\right)+O(\eta^2).\label{eq:surfaceweak}
\end{equation}
The limiting non-tension surface slopes are therefore $3/40$, $3/20$ and $3/10$ for KO, FS and KB. These are constraints on the specified density shape and boundary derivative, not universal material bounds.

For FS and $\sslope=1/2$, the positive-pressure boundary dominant-energy limit is obtained by setting Eq.~\eqref{eq:FSstress} to unity. Its positive root satisfies
\begin{equation}
 \eta^3-2\eta^2-23\eta-12=0,\label{eq:FSDECpoly}
\end{equation}
giving $\eta=6.095932$ and $u=0.429537$. The KB surface root is obtained directly from Eq.~\eqref{eq:surfaceidentity}. The earlier whole-profile limits quoted in Section~\ref{sec:geometry} are found by minimizing $1-\max(|p_r|,|p_t|)/\rho$ over $0\leq r/R\leq1$ and then locating its first zero in $\eta$. The minimization includes endpoints and is locally refined around each mesh minimum.

The mass maps also illustrate why a turning point must not be assumed. Apart from a common positive dimensional constant, $M_{\rm KO}^2=\eta^3(3+2\eta)/(1+2\eta)^4$ and $M_{\rm FS}^2=\eta^3(3+\eta)/(1+\eta)^4$. Their logarithmic derivatives are
\begin{align}
 \frac{\dd\log M_{\rm KO}^2}{\dd\eta}
 &=\frac{9+2\eta}{\eta(3+2\eta)(1+2\eta)}>0,\label{eq:KOmonotone}\\
 \frac{\dd\log M_{\rm FS}^2}{\dd\eta}
 &=\frac{9+\eta}{\eta(3+\eta)(1+\eta)}>0.\label{eq:FSmonotone}
\end{align}
Their first radial instabilities are therefore not mass maxima of these geometrically prescribed sequences. For KB, the sign of the mass derivative is controlled by $5-2\eta+(6\eta-5)e^{-\eta}$; it remains positive throughout the first dominant-energy-admissible interval used in the stability scan. The first mass crossing is selected in the matched calculation regardless of the behavior of the map at still larger $\eta$.

Finally, Eq.~\eqref{eq:geometrymaps} shows that $a\propto\rhos$, while $R$ and $M$ scale as $\rhos^{-1/2}$. Expressing the response equations in $x=r/R$ removes the density scale from their dimensionless coefficients. These scalings give Eq.~\eqref{eq:scaling}.

\section{Regular radial modes and their weak-field limit}\label{app:radial}
For either E or L, eliminate $\delta\sigma$ and substitute Eq.~\eqref{eq:radial1} into Eq.~\eqref{eq:radial2}. The system may be written
\begin{equation}
 \zeta'=A\zeta+B\Pi,\qquad
 \Pi'=C\zeta+D_1\Pi+\omega^2W\zeta,\qquad \Pi=\Delta p_r,\label{eq:radialmatrix}
\end{equation}
where
\begin{equation}
 A=-\frac3r-\frac{2\sigma}{r(\rho+p_r)}+\psi',\qquad
 B=-\frac{1}{r\mathcal G},\qquad
 W=e^{2(\lambda-\psi)}(\rho+p_r)r.\label{eq:ABW}
\end{equation}
Write the common coefficient as
\begin{align}
 C_*={}&-4p_r'-8\pi(\rho+p_r)e^{2\lambda}rp_r+r(\rho+p_r)(\psi')^2\nonumber\\
 &+2\sigma(4/r+\psi')+2\sigma'.
\end{align}
Then $C_E=C_*+2\sigma A$, $C_L=C_E-2\sigma'$ and $D_1=2\sigma B-\psi'-4\pi(\rho+p_r)re^{2\lambda}$. None depends on the eigenvalue. Eliminating $\Pi$ gives
\begin{equation}
 \zeta''-T\zeta'-U\zeta=BW\omega^2\zeta,\label{eq:secondorder}
\end{equation}
with
\begin{equation}
 T=A+\frac{B'}B+D_1,\qquad
 U=A'-\left(\frac{B'}B+D_1\right)A+BC.\label{eq:TU}
\end{equation}
Let $\mu=\exp[-\int T\,\dd r]>0$. Then
\begin{equation}
 (\mu\zeta')'-\mu U\zeta+\omega^2w\zeta=0,
 \qquad w=-\mu BW>0.\label{eq:sturm}
\end{equation}
The positivity follows from $\mathcal G>0$, $\rho+p_r>0$ and $Z>0$. At the surface, $\Pi(R)=0$ gives the eigenvalue-independent Robin condition $\zeta'(R)=A(R)\zeta(R)$. Near the centre, $T=-4/r+O(r)$ and $\mu\propto r^4$. The finite central solution selects the regular central condition. At the other endpoint $W(R)>0$, $\mathcal G(R)>0$, and the one-sided coefficients and Robin boundary term are finite. The multiplication potential $K$ is bounded on the closed interior under these hypotheses. A vanishing-density surface or vanishing surface sound speed would require a separate endpoint analysis. This reduction justifies use of the nodeless radial mode as the lowest eigenvalue for each of the specified problems; it does not relate the spectrum to an equilibrium mass derivative.

On a fixed regular equilibrium, E and L have the same $A,B,D_1,W$, positive weight $w$, integrating factor $\mu$ and boundary conditions. The difference in their potentials is
\begin{equation}
 U_L-U_E=B(C_L-C_E)=\frac{2\sigma'}{r\mathcal G}.
\end{equation}
Since $\sigma'=O(r)$, this expression has a finite central limit for $\mathcal G(0)>0$. Integration by parts gives the same surface contribution $-\mu(R)A(R)v(R)^2$ to the numerators of the two Rayleigh quotients, while the regular central term vanishes. For any common nonzero admissible real trial displacement $v$,
\begin{equation}
 \mathcal R_L[v]-\mathcal R_E[v]
 =\frac{\int_0^R 2\mu\sigma' v^2/(r\mathcal G)\,\dd r}
 {\int_0^R w v^2\,\dd r}.
\end{equation}
The min--max principle orders every pair of corresponding eigenvalues: $\sigma'\geq0$ throughout implies $\omega^2_{n,L}\geq\omega^2_{n,E}$, and $\sigma'\leq0$ throughout gives the reverse inequality. A varying sign leaves the order undecided by this test. The quotient difference uses the same trial function in both terms, whereas the two fundamental eigenfunctions may differ.

The quotient difference is precisely the $wv^2$-weighted average of $K=2\sigma'/W$, since $w=-\mu BW$. It lies between $\inf K$ and $\sup K$ for every admissible $v$. Applying the min--max principle on the common domain gives the same two bounds for $\omega_{n,L}^2-\omega_{n,E}^2$ at every mode index. For the fundamental mode, take $v=\zeta_{0,E}$ in $\omega_{0,L}^2\leq\mathcal R_L[v]$ to obtain the upper bound in Eq.~\eqref{eq:gapbracket}. Taking $v=\zeta_{0,L}$ in $\omega_{0,E}^2\leq\mathcal R_E[v]$ gives the lower bound. Both eigenfunctions have the same weighted normalization. For a real trial displacement the Eulerian quadratic form is
\[
 q_E[v]=\int_0^R\mu\big[(v')^2+U_E v^2\big]\,\dd r-\mu(R)A(R)v(R)^2 .
\]
The form domain is the completion of smooth, centre-regular trial functions in the shifted Eulerian form norm $(q_E[v]+c\|v\|_w^2)^{1/2}$, with $c$ chosen to make this a positive norm equivalent to the energy norm. The regular and irregular central branches behave as $1$ and $r^{-3}$, respectively. Only the former is square integrable with $w\sim r^4$. Adding a bounded real potential $\theta K$ preserves this form domain.

The numerical centre conditions use the leading regular branch. A change in the small starting radius can introduce the other local solution, but its coefficient is suppressed as the start approaches the centre. The tests vary $x_{\min}$ from $10^{-3}$ to $10^{-6}$ while changing resolution and tolerances. Node counts and the surface residual are saved for each root, rather than accepting a root finder return value alone.

For $\eta\to0$ at fixed $\rhos$, the sphere becomes uniform in density to leading order, gravity and equilibrium anisotropy vanish in the scaled equations, and $c_r^2\to\sslope$. Writing $x=r/R$, elimination of the pressure perturbation gives
\begin{equation}
 \frac{\dd^2\zeta}{\dd x^2}+\frac4x\frac{\dd\zeta}{\dd x}
                +k^2\zeta=0,\qquad k^2=\frac{\omega^2R^2}{\sslope}.\label{eq:weakacoustic}
\end{equation}
Its regular solution is proportional to $j_1(kx)/x$, where $j_1$ is the spherical Bessel function. The zero Lagrangian pressure condition is $3\zeta(1)+\zeta_x(1)=0$. Using $2j_1(k)+kj_1'(k)=kj_0(k)$, the first nontrivial root is $k=\pi$, so
\begin{equation}
 \lim_{\eta\to0}\omega_0^2R^2=\sslope\pi^2.\label{eq:acousticlimit}
\end{equation}
For $\sslope=1/2$, all six numerical sequences approach $4.934802$ as $\eta$ decreases. At $\eta=10^{-5}$ the largest relative difference from this limiting value is $4.8\times10^{-5}$; the difference decreases approximately linearly with $\eta$, as expected for the leading relativistic and nonuniform-density corrections.

\section{Slow rotation with anisotropic stress}\label{sec:rotation}
To first order in a uniform angular velocity $\Omega$, the metric contains the frame-dragging term through $\dd\phi-\omega_{\rm fd}(r)\dd t$. Define $\bar\omega=\Omega-\omega_{\rm fd}$; this notation distinguishes the rotational field from the radial-mode frequency. For a radial anisotropy direction, the anisotropic extension of the Hartle calculation~\cite{hartle1967slowly,hartle1968slowly,silva2015tidal,beltracchi2024} gives
\begin{equation}
 \frac{\dd}{\dd r}\left(r^4j\bar\omega'\right)
 =16\pi r^4e^{\lambda-\psi}(\rho+p_t)\bar\omega,
 \qquad j=e^{-\psi-\lambda}=e^{-\psi}\sqrt Z.\label{eq:rotation}
\end{equation}
The central conditions are $\bar\omega(0)=1$ and $\bar\omega'(0)=0$, where the normalization is arbitrary. Matching to $\bar\omega_{\rm ext}=\Omega-2J/r^3$ yields
\begin{equation}
 I=\frac{J}{\Omega}
  =\frac{R^4\bar\omega'(R)}{6[\bar\omega(R)+R\bar\omega'(R)/3]}.\label{eq:Iboundary}
\end{equation}
The mass and static radius used here receive no first-order rotational correction.

The distinction between $p_t$ and $p_r$ is essential. The static field equations imply
\begin{equation}
 \frac{j'}j=-\frac{4\pi r(\rho+p_r)}Z.\label{eq:jprime}
\end{equation}
The perfect-fluid expression $(r^4j\bar\omega')'+4r^3j'\bar\omega=0$ would therefore replace $\rho+p_t$ on the right-hand side of Eq.~\eqref{eq:rotation} by $\rho+p_r$. Those equations coincide only in the isotropic limit.

\begin{figure}[!htbp]
\centering\includegraphics[width=119mm]{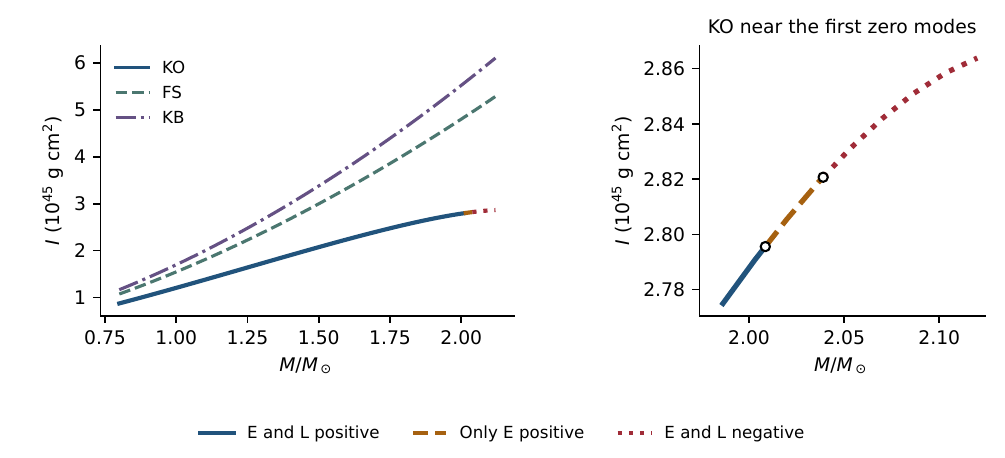}
\caption{First-order moments of inertia obtained from the anisotropic frame-dragging equation on the modified-Chaplygin equilibria. The enlargement resolves the two KO zero modes. The three KO line styles give the same radial classifications as in Fig.~\ref{fig:massradius}.}\label{fig:inertia}
\end{figure}

\begin{figure}[!htbp]
\centering\includegraphics[width=119mm]{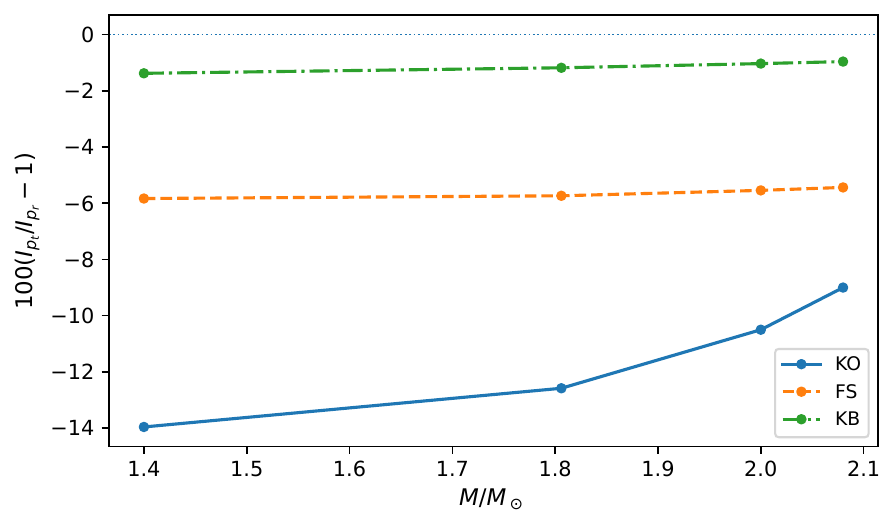}
\caption{Relative change in the moment of inertia when the rotational source is changed from $\rho+p_r$ to the anisotropic source $\rho+p_t$, with the equilibrium background held fixed. The denominator is the radial-pressure-source calculation, not an observational estimate.}\label{fig:inertiacorrection}
\end{figure}

All quantitative rotational results use Eq.~\eqref{eq:rotation}. Table~\ref{tab:rotation} gives the matched values, and Fig.~\ref{fig:inertia} shows directly integrated sequences rather than empirical fits. The ordering $I_{\rm KO}<I_{\rm FS}<I_{\rm KB}$ persists at each matched mass. The smaller KO radius and stronger central concentration both contribute to its smaller inertia. The stress contribution is nevertheless appreciable: replacing the radial-pressure source by the appropriate tangential-pressure source reduces the matched KO inertias by about $9$--$14$ per cent, the FS inertias by about $5.4$--$5.8$ per cent, and the KB inertias by about $1.0$--$1.4$ per cent. Figure~\ref{fig:inertiacorrection} isolates this equation-level difference.

\begin{table}[!htbp]
\caption{Calculated first-order moments of inertia for the modified-Chaplygin models, using the anisotropic source $\rho+p_t$. Here $\bar I=I/M^3$, and $\delta I=100(I_{p_t}/I_{p_r}-1)$ compares with the same background integrated using $\rho+p_r$ in the source. The ratio isolates the rotational effect of the pressure anisotropy at fixed equilibrium.}\label{tab:rotation}
\centering
\begin{tabular*}{\textwidth}{@{\extracolsep{\fill}}l l r r r}
\toprule
$M/\Msun{}$ & Family & $I\,[10^{45}\,\mathrm{g\,cm^2}]$ & $\bar I$ & $\delta I\,[\%]$ \\
\midrule
1.400 & KO & 1.903165 & 15.99727 & $-13.965$ \\
1.400 & FS & 2.678528 & 22.51468 & $-5.834$ \\
1.400 & KB & 3.004365 & 25.25354 & $-1.377$ \\
\midrule
1.806 & KO & 2.556386 & 10.00983 & $-12.587$ \\
1.806 & FS & 4.059869 & 15.89690 & $-5.737$ \\
1.806 & KB & 4.634595 & 18.14731 & $-1.180$ \\
\midrule
2.000 & KO & 2.787952 & 8.03802 & $-10.504$ \\
2.000 & FS & 4.799629 & 13.83793 & $-5.544$ \\
2.000 & KB & 5.519551 & 15.91356 & $-1.032$ \\
\midrule
2.080 & KO & 2.847621 & 7.29871 & $-9.004$ \\
2.080 & FS & 5.119527 & 13.12180 & $-5.439$ \\
2.080 & KB & 5.904233 & 15.13307 & $-0.960$ \\
\bottomrule
\end{tabular*}
\end{table}

The same integration has a useful independent normalization check:
\begin{equation}
 I=\frac{8\pi}{3}\int_0^R(\rho+p_t)e^{\lambda-\psi}
                 r^4\frac{\bar\omega}{\Omega}\,\dd r.\label{eq:Ivolume}
\end{equation}
The volume integral and exterior flux agree to better than $10^{-12}$ in relative terms for the matched set. This is an internal check of the numerical implementation, not a bound on uncertainties in the material model. At first rotational order the equilibrium anisotropy enters directly; the radial E and L prescriptions are not used in Eq.~\eqref{eq:rotation}.

\section{A restricted tidal diagnostic and its boundary dependence}\label{sec:tidal}
A tidal Love number characterizes a perturbative response, not just an equilibrium metric. On an anisotropic background the perturbed tangential stress and the behavior of the material surface must be specified. The radial prescriptions in Eq.~\eqref{eq:closures} do not by themselves define a quadrupolar constitutive law. Accordingly, no physical anisotropic Love number is inferred from the calculation below.

The exterior matching follows the relativistic tidal formalism~\cite{damour2009relativistic,binnington2009relativistic}. To make the limitation quantitative, we apply the same isotropic-bulk response operator to each background. Let $H$ be the static quadrupolar metric-perturbation amplitude and $y=rH'/H$. The diagnostic equation is
\begin{equation}
 ry'+y^2+Fy+r^2Q=0,\qquad y(0)=2,\label{eq:tidaly}
\end{equation}
with
\begin{align}
 F&=\frac{1-4\pi r^2(\rho-p_r)}Z,\label{eq:tidalF}\\
 Q&=\frac{4\pi}{Z}\left[5\rho+9p_r+\frac{\rho+p_r}{c_r^2}\right]
       -\frac6{r^2Z}-4(\psi')^2.\label{eq:tidalQ}
\end{align}
We use the perfect-fluid bulk coefficients~\cite{hinderer2008love,hinderer2010tidal} in both surface-matching calculations.

For a perfect-fluid self-bound star, the surface density discontinuity changes the logarithmic derivative entering the exterior Love-number expression~\cite{postnikov2010tov}:
\begin{equation}
 y(R^+)=y(R^-)-J_s,\qquad J_s=\frac{4\pi R^3\rhos}{M}.\label{eq:tidaljump}
\end{equation}
We use the perfect-fluid jump as a boundary convention and evaluate the diagnostic with and without it. Applying a physical jump to the anisotropic surface would require a derivation of its perturbed junction conditions. Superscript $(0)$ means that the exterior formula is evaluated using $y^-=y(R^-)$; superscript $(J)$ means that it is evaluated using $y^--J_s$. The relativistic exterior function $k_2(u,y)$ is given in Appendix~\ref{app:tide}, and
\begin{equation}
 \Lambda_{\diag}^{(0)}=\frac23 k_2(u,y^-)u^{-5},\qquad
 \Lambda_{\diag}^{(J)}=\frac23 k_2(u,y^--J_s)u^{-5}.\label{eq:tidaldiags}
\end{equation}

The difference between the two columns isolates the effect of the surface jump on the diagnostic.

\begin{figure}[!htbp]
\centering\includegraphics[width=119mm]{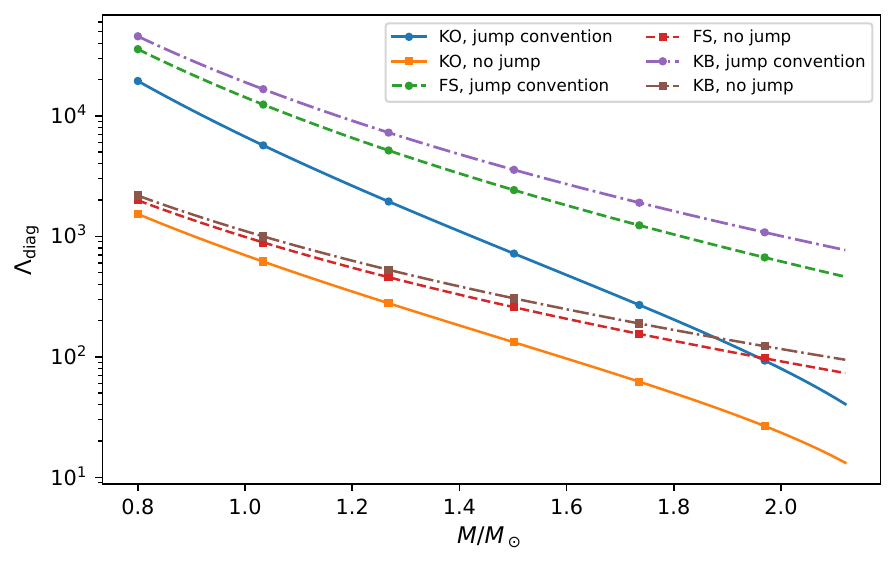}
\caption{The common isotropic-bulk tidal diagnostic evaluated with and without the finite-density perfect-fluid surface jump. Both sets are diagnostic outputs, not anisotropic stellar deformabilities. Circles include the surface jump and squares omit it; line styles identify the geometry. The large change of scale illustrates why an undocumented surface convention can produce misleading apparent agreement with an observed tidal interval.}\label{fig:tidal}
\end{figure}

Table~\ref{tab:tides} and Fig.~\ref{fig:tidal} show the numerical consequence. At $1.4\,\Msun$, the no-jump KO value is $182.209$, whereas the jump-corrected diagnostic is $1102.895$. The corresponding FS values are $328.225$ and $3324.827$, and the KB values are $384.134$ and $4798.611$. The ordering among the three geometries survives in this common diagnostic, but its absolute values and relative separations depend strongly on the boundary convention.

The weak-field limit fixes the sign of the surface jump. Since the average density tends to the common surface density as $\eta\to0$, $J_s\to3$, while the regular interior solution tends to $y^-=2$. The jump-corrected output then approaches $y^+=-1$ and $k_2=3/4$, the Newtonian constant-density value. This limit checks the sign and normalization of the surface jump.

\section{Rotational normalization and tidal exterior function}\label{app:tide}
Integrating Eq.~\eqref{eq:rotation} from the centre to the surface gives
\begin{equation}
 R^4j(R)\bar\omega'(R)=16\pi\int_0^R
 r^4e^{\lambda-\psi}(\rho+p_t)\bar\omega\,\dd r.\label{eq:rotationintegral}
\end{equation}
The matching conditions set $j(R)=1$. Dividing by $6\Omega$ gives Eq.~\eqref{eq:Ivolume}, independently of the arbitrary central normalization. Near the centre,
\begin{equation}
 \bar\omega(r)=1+\frac{8\pi}{5}(\rho_c+p_c)r^2+O(r^4),\label{eq:rotationcentre}
\end{equation}
which supplies regular initial data. In the weak-field limit, $p_t/\rho\to0$ and the density becomes uniform, so Eq.~\eqref{eq:Ivolume} reduces to $I/(MR^2)\to2/5$.

The exterior quadrupolar Love-number function used in the diagnostic is~\cite{hinderer2010tidal,postnikov2010tov}
\begin{equation}
 k_2(u,y)=\frac{8u^5}{5}(1-2u)^2\frac{\mathcal A}{\mathcal B},\label{eq:k2}
\end{equation}
where
\begin{align}
 \mathcal A={}&2+2u(y-1)-y,\label{eq:k2A}\\
 \mathcal B={}&2u\{6-3y+3u(5y-8)\}\nonumber\\
 &+4u^3\{13-11y+u(3y-2)+2u^2(1+y)\}\nonumber\\
 &+3(1-2u)^2\mathcal A\log(1-2u).\label{eq:k2B}
\end{align}
The two choices of $y$ are specified in Eq.~\eqref{eq:tidaldiags}. The denominator contains cancellations at small $u$; extended precision is used for the weak-field tests. At finite matched compactness, the identity $\Lambda_{\diag}=(2/3)k_{2,\diag}u^{-5}$ is checked before rounding. Numerical agreement with this algebraic identity is not evidence that the isotropic bulk equation is a complete anisotropic perturbation system.

\begin{table}[!htbp]
\caption{Boundary sensitivity of the common isotropic-bulk tidal diagnostic. Superscript $(0)$ uses the interior value $y^-$ without a jump; superscript $(J)$ includes the finite-density perfect-fluid jump $y^+=y^--J_s$. Neither column is a physical anisotropic deformability. The $2.08\,\Msun{}$ KO background is also radially unstable for both modified-Chaplygin stress prescriptions.}\label{tab:tides}
\centering
\begin{tabular*}{\textwidth}{@{\extracolsep{\fill}}l l r r r r}
\toprule
$M/\Msun{}$ & Family & $y^-$ & $J_s$ & $\Lambda_{\rm diag}^{(0)}$ & $\Lambda_{\rm diag}^{(J)}$ \\
\midrule
1.400 & KO & 1.853242 & 1.788367 & 182.209 & 1102.895 \\
1.400 & FS & 1.828989 & 2.454892 & 328.225 & 3324.827 \\
1.400 & KB & 1.833901 & 2.709431 & 384.134 & 4798.611 \\
2.080 & KO & 2.054773 & 1.196000 & 16.299 & 51.696 \\
2.080 & FS & 1.766699 & 2.271657 & 78.979 & 508.636 \\
2.080 & KB & 1.766107 & 2.602648 & 101.241 & 840.126 \\
\bottomrule
\end{tabular*}
\end{table}

\section{Numerical reproducibility}\label{app:repro}
For the dimensional tables we used $G=6.67430\times10^{-8}\,\mathrm{cm^3\,g^{-1}\,s^{-2}}$, $c=2.99792458\times10^{10}\,\mathrm{cm\,s^{-1}}$ and $G\Msun/c^2=1.47662504\,\mathrm{km}$. With $I$ in geometrized $\mathrm{km^3}$, multiplication by $10^{-30}c^2/G=0.0134659092150$ gives $I$ in units of $10^{45}\,\mathrm{g\,cm^2}$. Using $1\,\mathrm{MeV\,fm^{-3}}=1.602176634\times10^{32}\,\mathrm{J\,m^{-3}}$, we obtain $1\,\mathrm{km^{-2}}\simeq755382.1\,\mathrm{MeV\,fm^{-3}}$.

The fiducial density input for the matched configurations is $\rhos=1.1568946877440452\times10^{-4}\ \mathrm{km}^{-2}$. The interval in Table~\ref{tab:slopes} can be reproduced by solving the surface-pressure condition for its lower edge and the nodeless zero-frequency boundary problem for its upper edge. For the parenthetical entries with radially varying transport, replace the E potential by the one in Proposition~\ref{prop:variable}. Equation~\eqref{eq:massspan} converts the two edges into a mass ratio. The posterior comparison uses the released weighted mass--radius samples (ordered as weight, mass in solar units and equatorial radius in km) and the paired equal-weight samples (mass, radius). In each weighted file the sample weights are divided by their sum before the compactness cut in Section~\ref{sec:interpretation}. In the Choudhury et al. archive~\cite{dcdata} the filename prefix is \nolinkurl{J0437_3C50_BKG_AGN_hiMN_lowXPSI}. In the Salmi et al. archive~\cite{tsdata} it is \nolinkurl{J0740_gamma_NxX_lp40k_se001}. The weighted and equal-weight filenames append \nolinkurl{_wmrsamples.dat} and \nolinkurl{_mrsamples_post_equal_weights.dat}, respectively.

\FloatBarrier

\end{document}